\documentclass[twocolumn,trackchanges,resetfootnote,twocolappendix]{aastex701}
\usepackage{subcaption}
\usepackage{cleveref}
\usepackage{gensymb}
\usepackage{siunitx}
\usepackage{hyperref}
\usepackage{CJKutf8}
\shorttitle{Fullerenes in Orion with HEFE}
\shortauthors{R. Arun et al.}
\submitjournal{ApJL}
\begin{document}

\title{Fullerenes in Orion with HEFE: Evidence for Top-Down Formation from Polycyclic Aromatic Hydrocarbons}

\author[0000-0002-4999-2990,gname='Roy',sname='Arun']{Roy Arun}
\affiliation{Instituto de Estudios Astrof\'isicos, Facultad de Ingenier\'ia y Ciencias, Universidad Diego Portales, Av. Ej\'ercito Libertador 441, Santiago, Chile}
\affiliation{Millennium Nucleus on Young Exoplanets and their Moons (YEMS), Chile}
\affiliation{Center of Excellence in Astronomy and Astrophysics, Department of Physics and Electronics, CHRIST (Deemed to be University), Bangalore 560029, India}
\email[show]{arunroyon@gmail.com}
 
\author[0000-0002-3530-304X]{P. Manoj}
\affiliation{Department of Astronomy and Astrophysics, Tata Institute of Fundamental Research, Homi Bhabha Road, Colaba, Mumbai 400005, India}
\email[show]{manoj.puravankara@tifr.res.in}
 
\author[0000-0002-2585-0111]{B. Shridharan}
\affiliation{Department of Astronomy and Astrophysics, Tata Institute of Fundamental Research, Homi Bhabha Road, Colaba, Mumbai 400005, India}
\email{shridharan.1997@gmail.com}
 
\author[0009-0005-3978-3553]{S. A. Prasoon}
\affiliation{Center of Excellence in Astronomy and Astrophysics, Department of Physics and Electronics, CHRIST (Deemed to be University), Bangalore 560029, India}
\affiliation{NAT–Universidade Cidade de São Paulo, Rua Galvão Bueno, 868, 01506-000 Sao Paulo, SP, Brazil}
\email{prasoon.ashok.singh@gmail.com}  
 
\author[0000-0001-7629-3573]{S. Thomas Megeath}
\affiliation{Ritter Astrophysical Research Center, Department of Physics and Astronomy, University of Toledo, Toledo, OH 43606, USA}
\email{tommegeath@gmail.com}
 
\author[0009-0006-3123-053X]{Vinod Chandra Pathak}
\affiliation{Department of Astronomy and Astrophysics, Tata Institute of Fundamental Research, Homi Bhabha Road, Colaba, Mumbai 400005, India}
\email{vinodchandrapathak139@gmail.com} 
 
\author[0000-0002-9497-8856]{Himanshu Tyagi}
\affiliation{Ritter Astrophysical Research Center, Department of Physics and Astronomy, University of Toledo, Toledo, OH 43606, USA}
\email{tyagihimanshu027@gmail.com}
 
\author[0000-0003-3119-2087]{Jeong-Eun Lee}
\affiliation{Department of Physics and Astronomy, Seoul National University, 1 Gwanak-ro, Gwanak-gu, Seoul 08826, Republic of Korea}
\email{lee.jeongeun@snu.ac.kr}
 
\author[0000-0003-0760-4483]{Adolf N. Witt}
\affiliation{Ritter Astrophysical Research Center, Department of Physics and Astronomy, University of Toledo, Toledo, OH 43606, USA}
\email{adolf.witt@utoledo.edu}  
 
\author[0000-0001-8876-6614]{Alessio Caratti o Garatti}
\affiliation{INAF--Osservatorio Astronomico di Capodimonte, Salita Moiariello 16, 80131 Napoli, Italy}
\email{alessio.caratti@inaf.it}
 
\author[0000-0002-0554-1151]{Mayank Narang}
\affiliation{Jet Propulsion Laboratory, California Institute of Technology, 4800 Oak Grove Drive, Pasadena, CA 91109, USA}
\email{mayankn1154@gmail.com}
 
\author[0000-0001-8341-1646]{David A. Neufeld}
\affiliation{William H. Miller III Department of Physics and Astronomy, The Johns Hopkins University, Baltimore, MD 21218, USA}
\email{neufeld@pha.jhu.edu}
 
\author[0000-0001-7591-1907]{Ewine F. van Dishoeck}
\affiliation{Leiden Observatory, Leiden University, PO Box 9513, 2300RA Leiden, The Netherlands}
\affiliation{Max-Planck-Institut f\"ur Extraterrestrische Physik, Gie\ss{}enbachstra\ss{}e 1, 85748 Garching bei M\"unchen, Germany}
\email{ewine@strw.leidenuniv.nl}
 
\author[0000-0002-6195-0152]{John J. Tobin}
\affiliation{National Radio Astronomy Observatory, 520 Edgemont Road, Charlottesville, VA 22903, USA}
\email{jtobin@nrao.edu}
 
\author[0000-0002-4540-6587]{Leslie W. Looney}
\affiliation{Department of Astronomy, University of Illinois, 1002 West Green Street, Urbana, IL 61801, USA}
\email{lwl@illinois.edu}
 
\author[0000-0002-4448-3871]{Pooneh Nazari}
\affiliation{Department of Physics, University of Warwick, CV4 7AL, Coventry, UK}
\affiliation{Institute of Astronomy, University of Cambridge, Madingley Rd, CB3 0HA, Cambridge, UK}
\email{pounehnazari@gmail.com}
 
\author[0000-0001-8227-2816]{Yao-Lun Yang}
\affiliation{RIKEN Cluster for Pioneering Research, Wako-shi, Saitama 351-0106, Japan}
\email{yaolunyang.astro@gmail.com}
 
\author[0000-0002-5903-8316]{Alice Zurlo}
\affiliation{Instituto de Estudios Astrof\'isicos, Facultad de Ingenier\'ia y Ciencias, Universidad Diego Portales, Av. Ej\'ercito Libertador 441, Santiago, Chile}
\affiliation{Millennium Nucleus on Young Exoplanets and their Moons (YEMS), Chile}
\email{alice.zurlo@mail.udp.cl}  
 
\author[0000-0002-9470-2358]{Lukasz Tychoniec}
\affiliation{Leiden Observatory, Leiden University, PO Box 9513, 2300RA Leiden, The Netherlands}
\email{tychoniec@strw.leidenuniv.nl}
 
\author[0000-0002-1369-1563]{Shih-Ying Hsu}
\affiliation{Institute of Astronomy and Astrophysics, Academia Sinica, 11F of Astro-Math Building, No.~1, Sec.~4, Roosevelt Road, Taipei 10617, Taiwan}
\email{seansyhsu@gmail.com}

\author[0000-0001-6522-7108]{Cheng-Han Hsieh \begin{CJK}{UTF8}{bsmi}(謝承翰)\end{CJK}}
\affiliation{The NASA Hubble Fellowship Program Sagan Fellow}
\affiliation{Department of Astronomy, The University of Texas at Austin, 2515 Speedway, Stop C1400, Austin, TX 78712-1205, USA}
\email{chenghan.hsieh@utexas.edu}
 
\author[0000-0001-6324-8482]{Seonjae Lee}
\affiliation{Department of Physics and Astronomy, Seoul National University, 1 Gwanak-ro, Gwanak-gu, Seoul 08826, Republic of Korea}
\email{sunjae627@snu.ac.kr} 
 
\author[0000-0002-5261-6216]{Eleonora Fiorellino}
\affiliation{Alma Mater Studiorum -- Universit\`a di Bologna, Dipartimento di Fisica e Astronomia ``Augusto Righi'', Via Gobetti 93/2, 40129 Bologna, Italy}
\email{eleonora.fiorellino2@unibo.it}
 
\author[0000-0002-5812-9232]{Thomas Stanke}
\affiliation{Max-Planck-Institut f\"ur Extraterrestrische Physik, Gie\ss{}enbachstra\ss{}e 1, 85748 Garching bei M\"unchen, Germany}
\email{tstanke049@gmail.com}
 
\author[0000-0002-6136-5578]{Samuel A. Federman}
\affiliation{Ritter Astrophysical Research Center, Department of Physics and Astronomy, University of Toledo, Toledo, OH 43606, USA}
\affiliation{INAF--Osservatorio Astronomico di Capodimonte, Salita Moiariello 16, 80131 Napoli, Italy}
\email{sam.federman@gmail.com}
 
\author[0000-0002-6447-899X]{Robert Gutermuth}
\affiliation{Department of Astronomy, University of Massachusetts Amherst, Amherst, MA 01003, USA}
\email{rob.gutermuth@gmail.com}
 
\author[0000-0001-8302-0530]{Dan M. Watson}
\affiliation{Department of Physics and Astronomy, University of Rochester, Rochester, NY 14627, USA}
\email{dmw@pas.rochester.edu}
 
\author[0009-0007-0745-9147]{Gopinathan Maheswar}
\affiliation{Indian Institute of Astrophysics, Sarjapur Road, Koramangala, Bangalore 560034, India}
\email{maheswar.g@iiap.res.in}  

\author[0000-0002-7254-191X]{Blesson Mathew}
\affiliation{Center of Excellence in Astronomy and Astrophysics, Department of Physics and Electronics, CHRIST (Deemed to be University), Bangalore 560029, India}
\email{blesson.mathew@christuniversity.in}   

%% AASTeX v7: \correspondingauthor prints "Corresponding Author: " at the
%% bottom left of page 1, next to the \email[show] addresses.
\correspondingauthor{P. Manoj}
\begin{abstract}
We report the first \textit{JWST} detection of buckminsterfullerene (C$_{60}$) emission in parts of the integral-shaped filament of Orion north of the Trapezium, a region predominantly irradiated by $\theta^1$~Ori~C. Using \textit{JWST} integral-field spectroscopy obtained with the Mid-Infrared Instrument and Near-Infrared Spectrograph, we analyzed 13 protostellar fields obtained as part of the \textit{JWST} Cycle 3 GO program {\it High Angular Resolution observations of Stellar Emergence in Filamentary Environments} (HEFE), and the nearby source d132--183. We detected the isolated 18.9~\micron\ C$_{60}$ band,
together with the 17.4 and 7.0~\micron\ features, toward five sources:
d132--183, HOPS~56, HOPS~60, HOPS~73, and HOPS~108. In every case, the
emission is spatially offset from the central target and traces externally
irradiated nebular material. All 14 regions in the study show polycyclic
aromatic hydrocarbon (PAH) emission bands. The C$_{60}$ vibrational modes are detected along with the 16.4~\micron\ PAH band and have low 7.7/8.6 PAH intensity
ratios associated with large PAHs, together with enhanced 11.0/11.2 ratios
indicative of ionization. The analysis of PAH population shows evidence for the
preferential destruction of smaller PAHs and the photoprocessing of large,
ionized PAHs, which are candidate precursors for C$_{60}$ formation. The
C$_{60}$ detections occur at moderate radiation fields
($G_0\simeq2\times10^{2}$--$10^{3}$). The non detection of corresponding C$_{60}$
bands in the Orion Bar, despite its stronger radiation field and large-PAH population, suggests that C$_{60}$ is not a uniformly inherited population of the Orion cloud, and is consistent with its local formation through a top-down process.
\end{abstract}

\section{Introduction}
%\resetfootnote

The interaction of ultraviolet (UV) radiation with interstellar carbon is prominently revealed through the 3--20~\micron\ emission bands of polycyclic aromatic hydrocarbons (PAHs), which are found across a wide range of astrophysical environments \citep{Allamandola1989ApJS...71..733A,Tielens2008ARA&A..46..289T,Werner2004ApJS..154..309W,Smith2007ApJ...656..770S}. The weaker 15--20~\micron\ PAH bands arise from skeletal modes of large aromatic species \citep{Boersma2010A&A...511A..32B,Peeters2012ApJ...747...44P}. Under far-ultraviolet irradiation (FUV; 6--13.6~eV) at intensities of $G_0\sim10^3$--$10^5$, PAHs in the photon-dominated regions (PDRs) containing $N_{\rm C}\gtrsim60$ carbon atoms get fully dehydrogenated and then lose successive C$_2$ units until the residual carbon skeleton folds into a closed cage in what is called the top-down formation channel \citep{Berne2015A&A...577A.133B,Zhen2014ApJ...797L..30Z}, a route that hydrogenated amorphous carbon (HAC) nanoparticles can follow as well \citep{Micelotta2012ApJ...761...35M}. Bottom-up formation from small hydrocarbons is not a viable alternative, since the densities prevailing in the PDRs are orders of magnitude too low for condensation to proceed on any reasonable timescale \citep{Micelotta2012ApJ...761...35M,Zhen2014ApJ...797L..30Z,Berne2015A&A...577A.133B}.

Fullerenes are closed carbon cages with exceptional stability, and the most stable species in the family is buckminsterfullerene (C$_{60}$; \citealp{Kroto1985Natur.318..162K}). \citet{Sellgren2007ApJ...659.1338S} first suggested C$_{60}$ as the carrier of the 17.4 and 18.9~\micron\ emission features in the reflection nebula NGC~7023. The first confirmed astronomical detection came from the planetary nebula Tc~1, where all four infrared-active vibrational modes of C$_{60}$ (7.0, 8.5, 17.4 and 18.9~\micron) were detected, together with C$_{70}$ \citep{Cami2010Sci...329.1180C}. \citet{Sellgren2010ApJ...722L..54S} confirmed the species as C$_{60}$ in NGC~7023, by also detecting the 7.0~\micron\ band, providing the first clear evidence of C$_{60}$ in interstellar photodissociation regions. Fullerene emission has since been reported in a range of evolved and young environments, including embedded YSOs and a Herbig Ae/Be star \citep{Roberts2012MNRAS.421.3277R}, the IC~348 star-forming region in the Perseus molecular cloud \citep{IglesiasGroth2019MNRAS.489.1509I}, reflection-nebula environments around numerous Herbig Ae/Be stars \citep{Arun2023MNRAS.523.1601A} and the ejecta of a luminous blue variable star \citep{Arun2025MNRAS.543.3214A}. 

\begin{figure*}
\centering
\includegraphics[width = 1.02\textwidth]{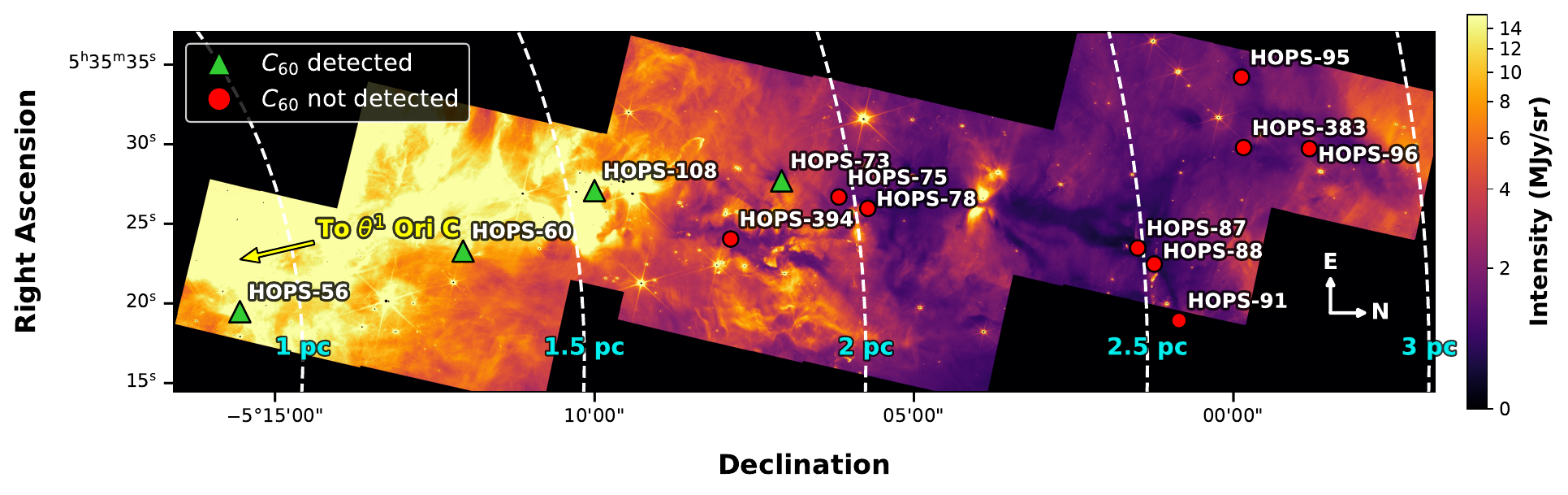}
\caption{NIRCam/F360M map of the HEFE field (intensity in MJy/sr; Gutermuth et al., in prep). Sources having C$_{60}$ detection highlighted with green triangles and non-detection shown in red circles. The dashed concentric rings indicate projected radial distances (from 1.0 to 3.0 pc) from the primary UV source, $\theta^1$ Ori C, assuming a distance to Orion of 390 pc. NU~Ori, the ionizing star of M~43, lies 0.37 pc east of HOPS~56, may contribute to their UV field. The yellow arrow designates the direction toward $\theta^1$ Ori C and d132-183 (with C$_{60}$ detection) is not covered in the image. Image is oriented north is to the right and east up.}
\label{fig:nircam}
\end{figure*}

The Orion Nebula Cluster (ONC) and the Integral-Shaped Filament (ISF) are part of the nearest massive star-forming complex (we adopt
$d = 390$~pc; \citealp{Kounkel2017ApJ...834..142K,Kounkel2018AJ....156...84K,Tobin2020ApJ...890..130T}), and the
UV field of the Trapezium cluster irradiates the region \citep{Tielens1993Sci...262...86T,Goicoechea2016Natur.537..207G,
Chown2024A&A...685A..75C}. The O7V star $\theta^1$~Ori~C is the most luminous
FUV source in the region and provides the largest single contribution to the region; the hot Trapezium members ($\theta^1$~Ori~A, B, and D), which are early B-type sources, also contribute to the total FUV budget of the ONC. NU~Ori and 42~Orionis excite their own H\,{\sc ii} regions, M\,43 and NGC~1977, near the southern and northern ends of the region studied here \citep{Pabst2020A&A...639A...2P}.
Both of the latter drive bounded bubbles whose shells reprocess a substantial fraction of their FUV output, limiting their reach outside their respective bubbles. We therefore quote projected distances from $\theta^1$~Ori~C throughout as a convenient reference, while noting that the incident field at any position is the sum of several sources and is further modulated by intervening gas and dust. $Spitzer$ observations have detected C$_{60}$ in the Orion foreground `Veil' south of $\theta^1$~Ori~C and Orion Bar \citep{Rubin2011MNRAS.410.1320R,Boersma2012ApJ...753..168B}. \textit{JWST} observations of the Orion Bar south of $\theta^1$~Ori~C did not provide a secure C$_{60}$ detection \citep{Chown2024A&A...685A..75C}, owing to the 18.9~\micron\ region being affected by residual artifacts. Also, to our knowledge, there have not been any reports of new C$_{60}$ detection using \textit{JWST} so far, even though the sensitivity has improved many-fold. 

A large survey program, \textit{High Angular Resolution observations of Stellar Emergence in Filamentary Environments} (HEFE; GO Program ID 5804; PI: S. T. Megeath; M. Narang et al., in prep; S. Lee et al., in prep; H. Tyagi et al., in prep; R. Gutermuth et al., in prep), provides a valuable data set for investigating the relationship between C$_{60}$ emission and PAH processing in Orion. Using the Near-Infrared Spectrograph (NIRSpec) and the Mid-Infrared Instrument (MIRI) Integral Field Unit (IFU) on board JWST, the HEFE program observed 13 Orion protostars along the northern part of the filament (from 1 to 3 pc from $\theta^1$ Ori C). This unique alignment provides a complementary spatial sequence for testing fullerene formation across a wide range of projected distances from the ionizing source. The coexistence of strong PAH emission, externally irradiated nebular structures, and spatially varying radiation fields makes Orion a natural laboratory for examining whether large PAHs can act as precursors for C$_{60}$.

In this Letter, we present a search for C$_{60}$ emission in and around 13 HEFE IFU fields north of $\theta^1$~Ori~C and in [BOM2000]~d132--183 (hereafter, d132--183), an edge-on protoplanetary disk, which lies nearest to $\theta^1$~Ori~C. We report the detection of C$_{60}$ vibrational bands near HOPS~56, HOPS~60, HOPS~73, HOPS~108, and d132--183 sources, tracing irradiated nebular material. To the best of our knowledge, this is the first \textit{JWST} report of C$_{60}$ emission in parts of the ISF north of the Trapezium. The PAH charge-size and band ratio analyses of our sample reveal that C$_{60}$-bearing regions have larger and more ionized PAHs, compared to C$_{60}$-lacking regions, indicative of a top-down formation route for C$_{60}$ from UV-processed PAHs.

%%%%%%%%%%%%%%%%%%%%%%%%%%%%%%%%%%%%%%%%%%%%%%%%%%%%%%%%%%%%%%
\section{Observations and data reduction}\label{sec:data}

We have used the \textit{JWST} observations from the Cycle 3 large GO program HEFE (PID: 5804; PI: T.~Megeath). This program obtained MIRI/MRS \citep{Wells2015PASP..127..646W, Labiano2021AA...656A..57L, Wright2015PASP..127..595W, Wright2023PASP..135d8003W,Argyriou2023A&A...675A.111A} and NIRSpec \citep{Jakobsen2022A&A...661A..80J, Boker2023PASP..135c8001B} IFU observations of 13 Class 0 sources along the ISF (OMC--2/3) north of the Orion Nebula \citep{Peterson2008hsf1.book..590P,Megeath2022PASP..134d2001M}, including NIRCam imaging
\citep{Rigby2023PASP..135d8001R, Rieke2023PASP..135b8001R}. We also use the data of d132--183 from GO~1741 (PI: A.~Potapov, \citealt{Potapov2026A&A...711A.135P}). NIRCam imaging was used to characterize the morphology of the region, while the PAH and C$_{60}$ analysis is based on the IFU spectroscopy. The MIRI/MRS data cover 4.9--28.0~\micron, including the main PAHs (6.2-16.4 \micron) and C$_{60}$ (7.0, 8.5, 17.4, and 18.9 \micron) bands, and the NIRSpec-G395M/F290LP data cover 2.87--5.27~\micron, containing the near-infrared 3.3 \micron\ PAH region. Details about the HEFE program can be found in \citet{Megeath2024jwst.prop.5804M}.

\begin{figure*}[htbp]
    \centering
    \includegraphics[width=\textwidth]{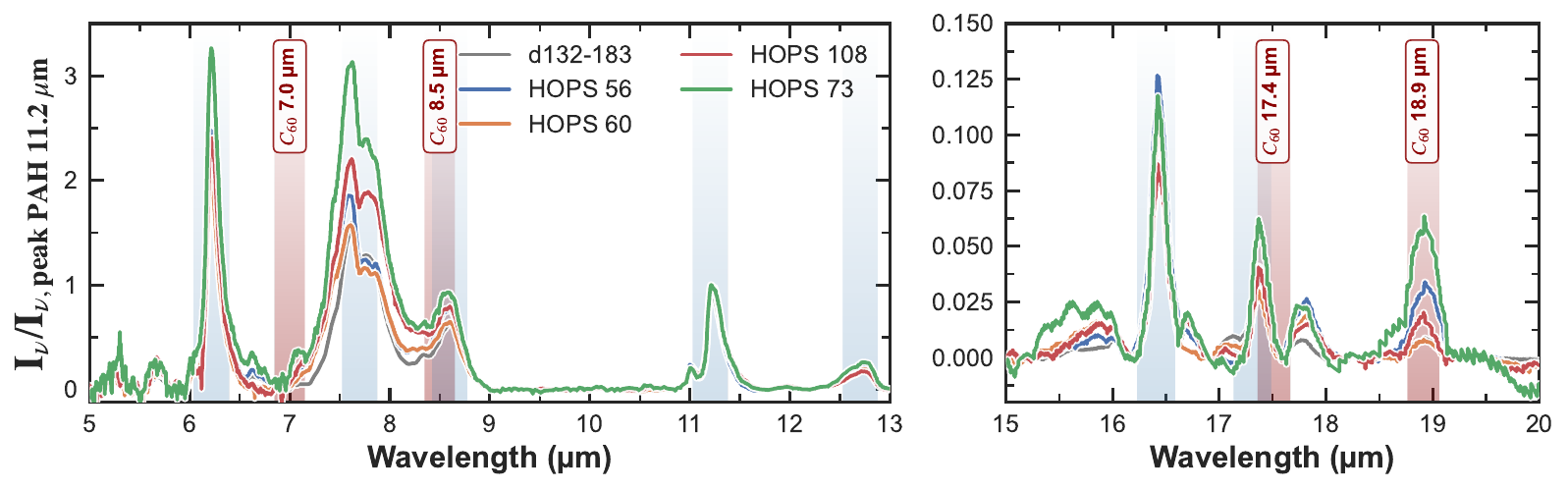}
    \caption{Continuum-subtracted MIRI spectra (normalized to the 11.2 \micron\ PAH peak) of five  C$_{60}$-detected sources. The 18.9~\micron\ C$_{60}$ features are clearly detected, along with the 17.4 and 7.0 \micron\ bands, which are blended with PAHs, while the 8.5 \micron\ C$_{60}$ feature is completely masked by intense PAHs. Red shaded regions indicate the positions of 7.0, 8.5, 17.4, and 18.9 \micron\ C$_{60}$ features and blue shaded regions the PAH bands.}
    \label{fig:miri_pah_fullerene}
\end{figure*}

The MIRI/MRS data were reduced using the \textit{JWST} Science Data Processing Pipeline (v2025.1; \citealt{Bushouse2024zndo..14153298B}) with calibration reference files v1.18.1 and CRDS context \texttt{jwst\_1364.pmap} (CRDS v12.1.5). We followed the standard three-stage pipeline (\texttt{Stage~1-3}), including detector and spectral calibration, cube building, and spectral extraction. Bad pixels were corrected using the \texttt{mingrad} algorithm, residual fringe correction was applied, and outlier detection was enabled during cube construction. The final products are flux-calibrated 3D spectral cubes for all 12 MIRI/MRS sub-bands.

The NIRSpec/IFU data were reduced using the \textit{JWST} Science Data Processing Pipeline (v2025.1; \citealt{Bushouse2024zndo..14153298B}) with calibration reference files v1.18.1 and CRDS context \texttt{jwst\_1363.pmap} (CRDS v12.1.5), following the standard three-stage reduction procedure, similar to MIRI. Further details of the HEFE MIRI-MRS and NIRSpec IFU data reduction can be found in  the upcoming HEFE papers~(S. Lee at al., in prep, H. Tyagi et al., in prep and M. Narang et al., in prep)

\begin{figure}
\centering
\includegraphics[width=\columnwidth]{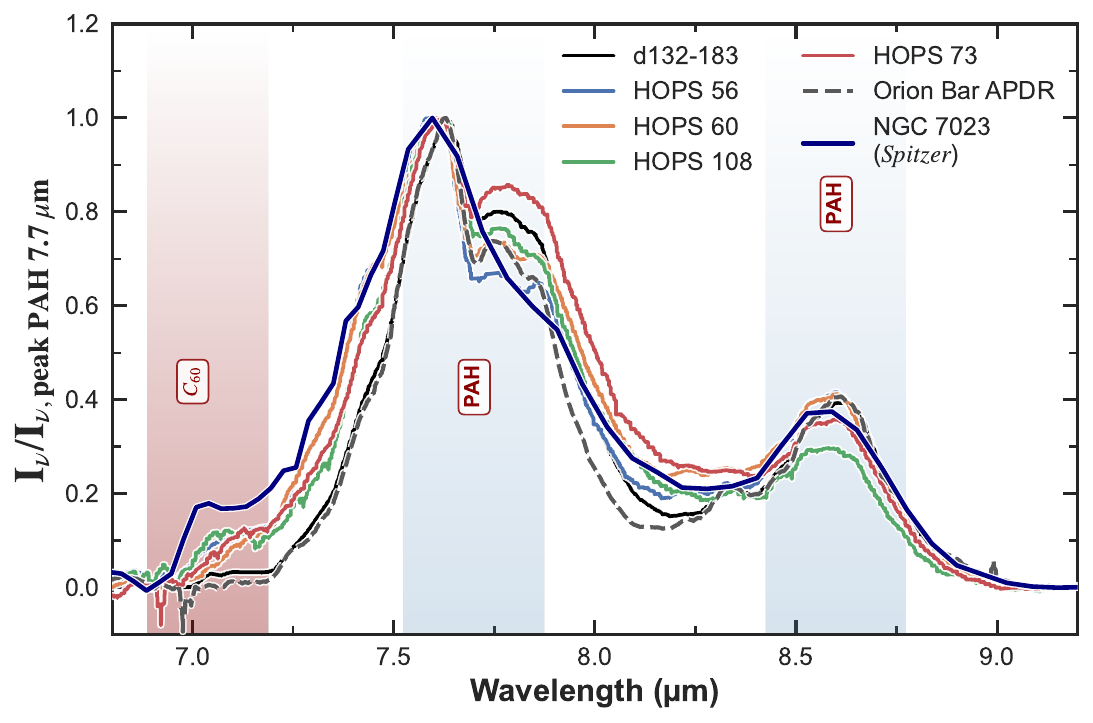}
\caption{Continuum-subtracted, 7.7~\micron-normalized MIRI spectra of the five C$_{60}$-detected sources (solid lines) compared with the Orion Bar atomic-PDR template (dashed black line) and NGC 7023 data. The 7.0~\micron\ C$_{60}$ band is shaded in red and the main PAH features (7.7,  8.6~\micron) in blue.}
\label{fig:c60_7um}
\end{figure}

\section{Analysis and Results}
\subsection{Fullerene and PAH detection}\label{subsec:fullerene}

We made use of Cube Analysis and Rendering Tool for Astronomy (CARTA; \citealp{Wang2026PASP..138b4506W}) to visually inspect the MIRI IFU cubes for the emission of isolated 18.9 \micron\ C$_{60}$ feature. Figure~\ref{fig:nircam} shows the sources with C$_{60}$ detection (green triangles) and without C$_{60}$ detection (red circles) in the NIRCam/F360M map of the HEFE field. All the 14 sources show ambient PAH emission in their MIRI IFU cubes. Out of the 14 sources, we clearly see ambient 18.9 \micron\ C$_{60}$ band feature in the IFU cubes of five sources (namely HOPS 56, 60, 73, 108, and d132-183, see Figure~\ref{fig:nircam}). In all four HOPS sources, the central aperture on the protostar does not show the 18.9 \micron\ band, which indicates the ambient origin of the C$_{60}$. The identification is also supported by the presence of 17.4 and 7.0 \micron\ emission, although they are affected by PAH blending, as commonly seen in C$_{60}$ detected reflection nebulae \citep{Sellgren2010ApJ...722L..54S,Berne2012PNAS..109..401B,Arun2023MNRAS.523.1601A}. Interestingly, these are also the fields spatially closest to $\theta^1$~Ori~C. HOPS 394, although it appears closer to $\theta^1$~Ori~C than HOPS 73, does not show 18.9 \micron\ band. This could be due to a 3D projection effect and/or it is more embedded and thus shielded from UV radiation, as also apparent in the NIRCam image (Figure \ref{fig:nircam}).

We constructed integrated flux maps around the 18.9~\micron\ feature to locate C$_{60}$ emission peaks. The map-making procedure, including the local continuum subtraction and band-integration method used to construct the 18.9~\micron\ C$_{60}$ maps, is described in Appendix~\ref{app:jafa}. The intensity integrated maps of C$_{60}$ detected sources are shown in Figure~\ref{fig:appendix_C60_maps}, which shows that the C$_{60}$ emission is not originating from the protostars and arises from the UV irradiated nebular gas. 

One-dimensional spectra were then extracted from the MIRI and NIRSpec cubes using circular apertures of 0.8$''$ radius under two considerations: first, the aperture should be centered on the C$_{60}$ detected region; second, the selected 0.8$''$ radius aperture should cover same spatial region uniformly from NIRSpec to Channel 4 short cubes. The continuum subtraction and the estimation of intensity for PAH and C$_{60}$ features are carried out from the methods adopted from \cite{Arun2025AJ....170..196A} and \cite{Zhang2025ApJS..280....4Z}, and described in Appendix~\ref{app:contsub}. \autoref{tab:integration} shows the integration interval of all aromatic features used in the study. For fields without C$_{60}$ detections, the 0.8$''$ aperture was selected at similar nebular regions away from the central protostars for a uniform comparison. The 12 MIRI/MRS sub-bands were stitched into continuous spectra using cumulative additive offsets measured in adjacent wavelength-overlap regions, following the method from \cite{VanDePutte2024A&A...687A..86V}, adopting Channel 1 SHORT as the reference sub-band. Statistical uncertainties were propagated through the offset corrections into the final stitched spectra. Figure~\ref{fig:miri_pah_fullerene} shows the extracted spectra, with C$_{60}$ and PAH emission marked as red and blue shaded regions respectively, for the five C$_{60}$ detected regions. The full atlas of spectra of 14 regions used in the study is shown in Figure~\ref{fig:1D_spectra}.  Table~\ref{tab:appendix_pah_c60} lists the integrated intensities of PAHs and C$_{60}$ bands. 

In all five fields the 18.9\micron\ band is detected at a signal-to-noise ratio of 4.6--20, and is centred at 18.91--18.93\micron\ with a FWHM of 0.17--0.23\micron. This matches NGC~7023, where the same fit to the \textit{Spitzer} high-resolution spectrum gives 18.94\micron\ and 0.20\micron, consistent with the \citet{Sellgren2007ApJ...659.1338S}. In the planetary nebula Tc~1 the band peaks at 18.89\micron\ and is broader (0.36\micron; \citealt{Cami2011IAUS..280..216C}), partly because C$_{70}$ bands blend with it \citep{Cami2011IAUS..280..216C,BernardSalas2012ApJ...757...41B}. The 17.4\micron\ band peaks at 17.38\micron\ (17.376--17.384\micron, FWHM 0.15--0.20\micron) in all five fields, matching the position of the C$_{60}$ band in Tc~1 (17.38\micron; \citealt{Otsuka2014MNRAS.437.2577O}) and in NGC~7023 (17.4 $\pm$ 0.1\micron; \citealt{Sellgren2007ApJ...659.1338S}). In NGC~7023 the 17.4\micron\ emission peaks both on the star, with the 18.9\micron\ C$_{60}$ band, and in the PDR, with the 16.4\micron\ PAH band, showing that it is a blend of C$_{60}$ and PAH emission \citep{Sellgren2010ApJ...722L..54S}. The same holds in our fields: HOPS~394, which has no 18.9\micron\ band, shows a 17.4\micron\ band at the same position (17.377\micron). We therefore take the 18.9\micron\ band as the primary evidence for C$_{60}$, and the 17.4\micron\ band as supporting evidence.

Further support for the C$_{60}$ identification comes from the 7.0~\micron\ band, which is hard to identify as it is blended with the blue wing of the intense 7.7~\micron\ PAH complex. \cite{Sellgren2007ApJ...659.1338S} reported the 17.4 and 18.9~\micron\ features in NGC~7023 and noted that they are a better wavelength match to the bands of neutral C$_{60}$, suggesting C$_{60}$ as their carrier; \cite{Sellgren2010ApJ...722L..54S} confirmed the identification by detecting the 7.0~\micron\ band. The continuum-subtracted spectra (normalized to the 7.7~\micron\ peak) show consistent 7.0~\micron\ excess in all five C$_{60}$ detected sources, and in HOPS 394, which did not show the 18.9~\micron\ band. A comparison with the PDRs4All Orion Bar atomic-PDR template, which exhibits intense PAH emission, shows that the feature is absent (Figure~\ref{fig:c60_7um}). The shape of the 7.0~\micron\ feature detected in the HEFE field is similar to the detection in NGC 7023 by \cite{Sellgren2010ApJ...722L..54S}. The newly reduced Spitzer data of NGC 7023 from The Spitzer Infrared Spectrograph Mapping Legacy Archive\footnote{https://irsa.ipac.caltech.edu/data/SPITZER/SIMLA/overview.html} (SIMLA : \citealp{Donnelly2026ApJS..284...44D}) is shown as reference in Figure~\ref{fig:c60_7um}. The 7.0~\micron\ C$_{60}$ feature is the most intense of all the shown spectra. The presence of this excess in the HEFE region gives additional evidence for the presence of C$_{60}$ species. The non-detection of the 18.9~\micron\ band in the Bar may reflect a lower C$_{60}$ abundance, although
residual fringing \citep{Chown2024A&A...685A..75C} and the steep continuum can also reduce its detectability
(Section~\ref{subsec:orionbar}). The 7.0~\micron\ band is not affected by the fringing and is not detected
either.

\subsection{Nature of PAHs}

All 14 extracted spectra show strong PAH emission at 6.2, 7.7, 8.6, 11.2 and
12.7~\micron (Figure~\ref{fig:1D_spectra}). Although all 14 spectra show 11.2~\micron\ PAH emission, the 11.0~\micron\ band is detected
($>3\sigma$) in only six of them, the five C$_{60}$ fields and HOPS~394, where it appears as a
distinct feature on the blue wing of the 11.2~\micron\ band, as in the Orion Bar
\citep{Chown2024A&A...685A..75C}. In the other eight fields it is below $3\sigma$ (at most
$2.8\sigma$) and we quote $3\sigma$ upper limits, in four of them (HOPS~75, 78, 87 and 95), in the remaining four the band is absent. The 11.0/11.2 PAH band ratio can be used as a measure of
PAH ionization, as the 11.0~\micron\ component is commonly associated with cationic
PAHs, while the 11.2~\micron\ band is dominated by neutral PAHs
\citep{Hudgins1999ApJ...516L..41H,Tielens2011EAS....46....3T}. Six regions, sequentially from
d132--183 to HOPS~394, show the 16.4 and 17.4~\micron\ PAH features associated with
large PAHs of 50--200 carbon atoms (Figure~\ref{fig:1D_spectra};
\citealt{Boersma2010A&A...511A..32B,Shannon2015ApJ...811..153S}). The 17.4/16.4 PAH band ratio
traces the ionization of these large PAHs \citep{Shannon2015ApJ...811..153S}. Thus the
inner fields, which receive strong UV, excite the large PAH populations that are
fullerene precursors \citep{Berne2012PNAS..109..401B,Berne2015A&A...577A.133B}. Two PAH band ratios,
3.3/11.2 and 7.7/8.6, are used as size tracers. The 3.3~\micron\ band arises from the
C--H stretching mode and is dominated by the smallest PAHs
\citep{Ricca2012ApJ...754...75R,Croiset2016A&A...590A..26C}. The 8.6~\micron\ band is
preferentially emitted by large, compact PAH cations, whereas the 7.7~\micron\ complex
receives contributions from a broader population of medium-sized and large PAHs
\citep{Bauschlicher2008ApJ...678..316B,Khan2026A&A...709A..39K}. Given the detection of
both PAHs and C$_{60}$ together, the nature of the PAH molecules (size, ionization) can
help us place the C$_{60}$ detections in a broader chemical context.

\begin{figure}[ht!]
    \centering
    \includegraphics[width=0.475\textwidth]{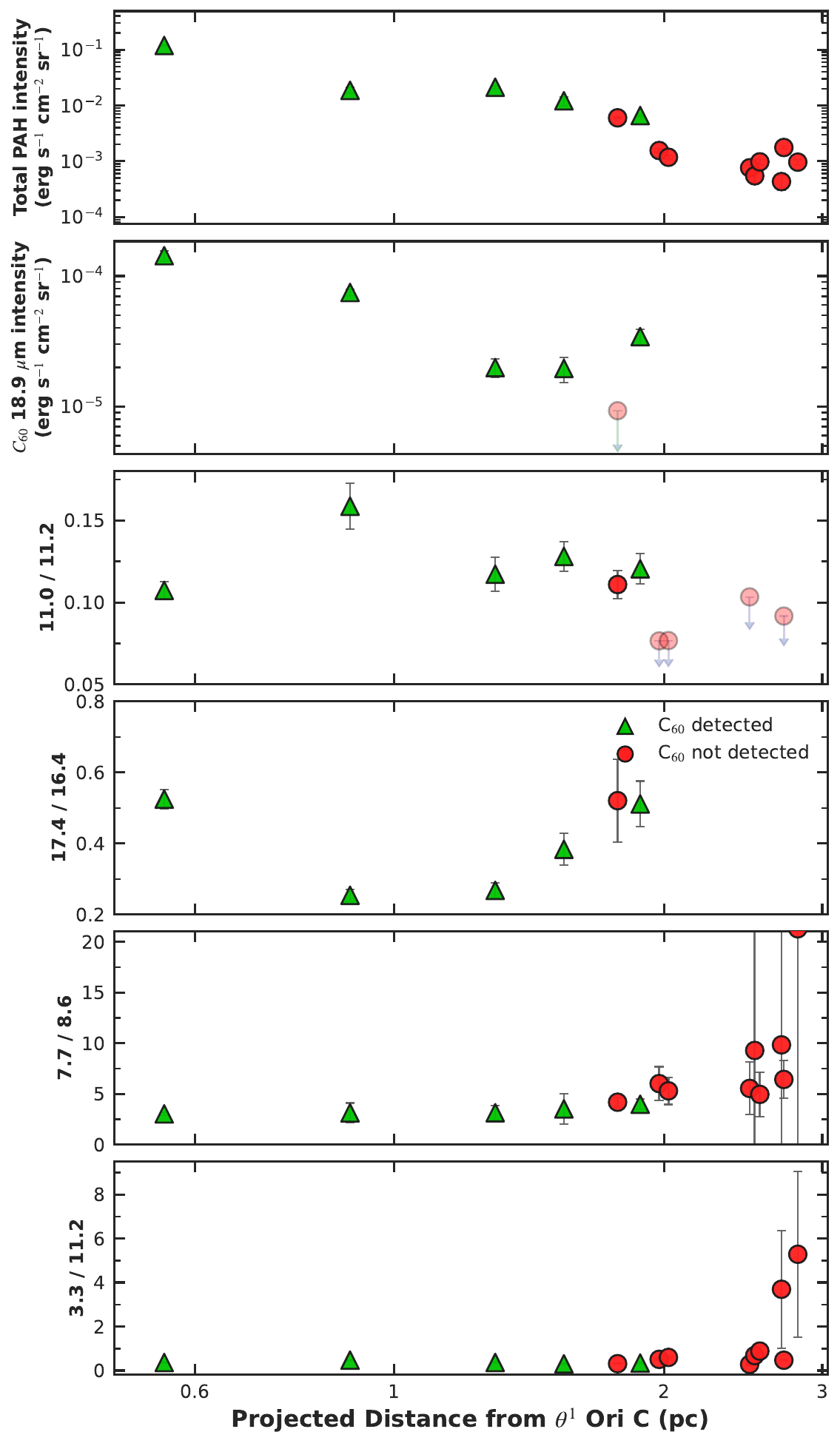}
    \caption{PAH and C$_{60}$ diagnostics plotted against projected distance from
    $\theta^1$~Ori~C. Green triangles mark the five C$_{60}$ detections and red circles
    the non-detections. Pale red circle with down arrow are upper limits. From top: total PAH intensity, 18.9~\micron\ C$_{60}$ intensity,
    and the 11.0/11.2, 17.4/16.4, 7.7/8.6 and 3.3/11.2 ratios. Fields in which the 11.0,
    16.4 and 17.4~\micron\ bands were undetected are omitted from those panels. }
    \label{fig:pah_distance}
\end{figure}
 
Figure~\ref{fig:pah_distance} shows several PAH intensities and ratios as a
function of projected distance from $\theta^1$~Ori~C. The total PAH and C$_{60}$
intensity\footnote{The total PAH intensity is the sum of the individual 3.3, 6.2, 7.7,
8.6, 11.0, 11.2, 12.7 and 16.4~\micron\ PAH intensities.} decreases as the projected
distance from $\theta^1$~Ori~C increases. This implies that the presence of PAHs and
C$_{60}$ scales with the UV flux from $\theta^1$~Ori~C. As seen in the third panel of
Figure~\ref{fig:pah_distance}, the 11.0/11.2 ratio is between 0.1 and 0.16 in the six regions nearest to $\theta^1$~Ori~C, indicating ionization of PAHs and as we move farther from the ionizing source, we do not detect the 11.0\micron\ cationic PAH band. At the same time, the 17.4/16.4 ratio shows no trend, because the
17.4~\micron\ band is a blend of PAH and C$_{60}$ emission. But these species are also
detected only in the six sources detected with 11.0\micron\ PAHs, possibly suggesting
that large PAHs are similarly ionized throughout the regions in which C$_{60}$ is found.
 
The trend of the 7.7/8.6 PAH ratio with projected distance provides evidence for the
preferential destruction of smaller PAHs, with carbon numbers $N_{\rm C}<50$. The
sources detected with C$_{60}$ show low and tightly clustered ratios of 7.7/8.6
$\simeq$ 3.0--4.0, whereas the remaining fields have systematically higher values that
rise from $\simeq$ 4.2 up to $\simeq$ 24 at the largest projected distances. The low
7.7/8.6 ratios measured closest to the ionizing source therefore indicate a relative
enhancement, or preferential survival, of large, compact PAHs in the strongly irradiated
regions. This can be seen in Figure~\ref{fig:1D_spectra}: the 8.6~\micron\ feature
weakens and disappears into the continuum of the 7--9~\micron\ PAH complex as the
projected distance from $\theta^1$~Ori~C increases. The 3.3/11.2 ratio follows the same
trend as 7.7/8.6, with the C$_{60}$-bearing fields again at the low end (last panel of
Figure~\ref{fig:pah_distance}). We do not read this as an independent
measurement, since the 3.3~\micron\ band is sensitive to extinction
\citep{Maragkoudakis2026A&A...709A..38M}, but it appears consistent with a systematic
shift in the PAH size distribution away from the smallest PAHs in the C$_{60}$-bearing
regions.
 
The nature of the PAH population in the region suggests that smaller PAHs are preferentially destroyed, while larger PAHs are ionized in the regions where C$_{60}$ is detected. We interpret this as evidence that the HEFE fields where C$_{60}$ is detected are ideal environments for photo-processed PAHs that can support C$_{60}$ formation
(see Section~\ref{pah_to_fullerene}).

\section{Discussion} \label{pah_to_fullerene}
\subsection{PAH charge and size dependence and top-down formation scenario}
 
\begin{figure*}
\centering
\includegraphics[width=0.49\textwidth]{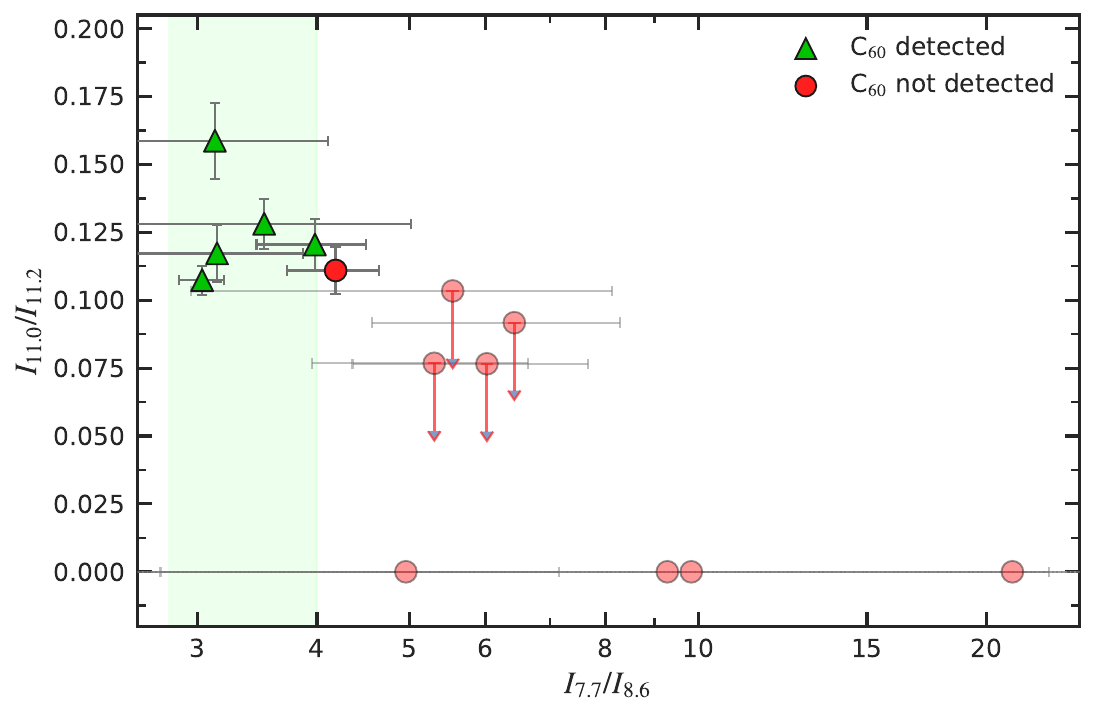}
\hfill
\includegraphics[width=0.49\textwidth]{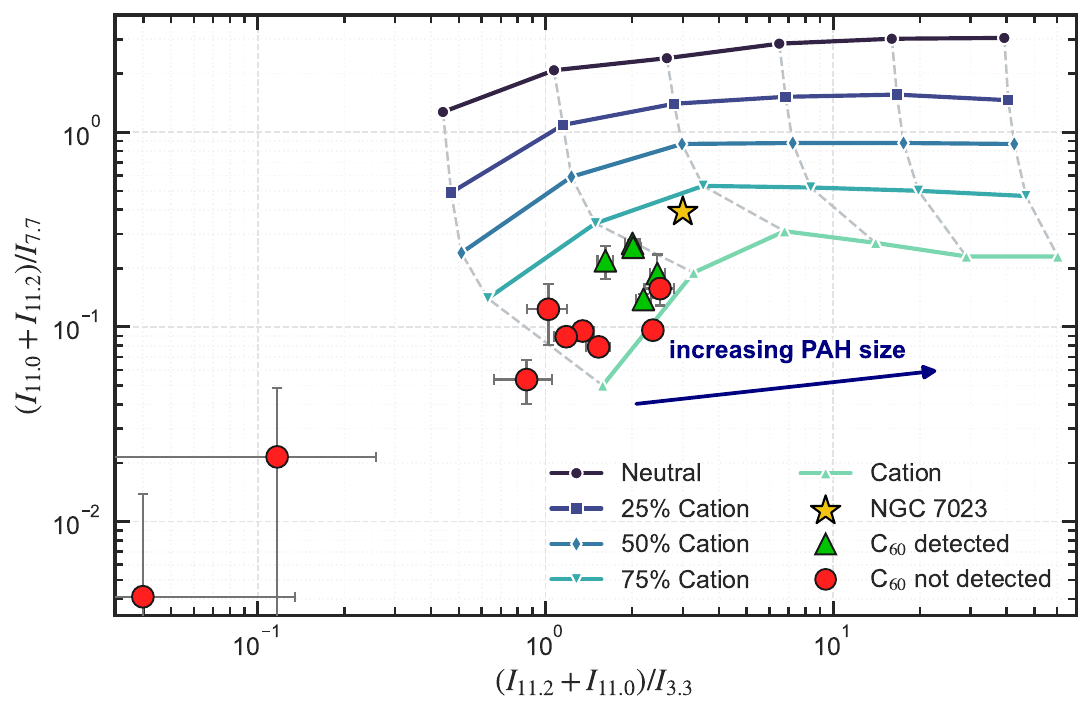}
\caption{The PAH charge-size comparison in the HEFE fields. Green triangles mark the five C$_{60}$ detections and
red circles the non-detections. \textit{Left:} Direct band ratios, 11.0/11.2 (charge) against
7.7/8.6 (size). \textit{Right:} the same fields on the 6~eV charge--size grid of
\citet{Maragkoudakis2020MNRAS.494..642M}, with NGC~7023 shown as the  star symbol.}
\label{fig:pah_charge_size}
\end{figure*}

The PAH diagnostics support a UV-driven top-down origin for the C$_{60}$ emission. The five C$_{60}$-detected fields are distinct from the rest of the sample by two direct band ratios. The 11.0/11.2 ratio measures the cationic-to-neutral balance and the 7.7/8.6 ratio, which traces size within the cation population.
As shown in the left panel of Figure \ref{fig:pah_charge_size}, the C$_{60}$-detected regions and HOPS 394 high 11.0/11.2 ratio and 11.0\micron\ feature are absent/upper limits in the eight other fields and show a lower 7.7/8.6 ratio compared to sources without C$_{60}$ detection, indicating that these fields have larger and more ionized PAHs. The same five fields also show 16.4 and 17.4~\micron\ emission (Figure~\ref{fig:1D_spectra}), attributed
to large aromatic species with $N_{\rm C}\simeq50$--200 \citep{Boersma2010A&A...511A..32B,Peeters2012ApJ...747...44P}.
Both size indicators therefore point to the same population, and their ranges encompass the
$N_{\rm C}\simeq60-66$ window within which C$_{60}$ can form by dehydrogenation followed by C$_{2}$ loss \citep{Berne2015A&A...577A.133B}.

For comparison, we also place the sources on the 6~eV PAH charge--size diagnostic grid of \citet{Maragkoudakis2020MNRAS.494..642M}, based on spectra from the NASA Ames PAHdb \citep{Mattioda2020ApJS..251...22M}, as shown in the right panel of Figure~\ref{fig:pah_charge_size}. We do not read this as an independent measurement, since the 3.3 and 11.2~\micron\ bands are both C--H modes carried by neutral PAHs and the calibration returns a relative rather than an
absolute $N_{\rm C}$ \citep{Maragkoudakis2023MNRAS.524.3429M}, but it appears consistent with a systematic increase in the PAH size distribution in the C$_{60}$-bearing regions. NGC 7023 returns $N_{\rm C}\simeq50$ on the same grid, below the 60 carbon atoms needed to build a fullerene. We therefore base our conclusions on the direct ratios. Recent SPHEREx \citep{Bock2026ApJ...999..139B} mapping of the diffuse PAHs on Orion Nebula finds the 3.3~\micron\ PAH emission spatially anticorrelated with Br$\alpha$, consistent with the small PAHs carrying this band being destroyed near harsh UV conditions \citep{Murgia2026ApJ..1004..176M}, indicative of photo-processing of PAHs in the region.

Although neutral C$_{60}$ is detected in all five HEFE fields, the vibrartional modes of its cation, 
C$_{60}^{+}$, at 6.4, 7.1, 8.2 and 10.5~\micron\ is not found. For a direct comparison, we use reflection nebulae NGC~7023 where C$_{60}$ and C$_{60}^{+}$ are detected \citep{Berne2012PNAS..109..401B,Berne2013A&A...550L...4B}. The charge state of C$_{60}$ is set by the
balance between photoionization and recombination with free electrons, and therefore scales with
$G_0/n_{\rm H}$, the ratio of the FUV field strength to the hydrogen nucleus density \citep{Berne2013A&A...550L...4B,Berne2017A&A...605L...1B}. In NGC~7023, C$_{60}^{+}$ is detected only within 7.5$''$ of HD~200775, where
$G_0>10^4$ \citep{Berne2013A&A...550L...4B}. In HEFE fields $G_0$ is 10--50 times lower, so C$_{60}$ is expected to be
predominantly neutral. A search for C$_{60}^{+}$ closer to the
Trapezium, in the Huygens region, where the radiation field is stronger, would test when C$_{60}$ becomes ionized.

Taken together, these results show that C$_{60}$ is detected only in the HEFE fields closest to
$\theta^1$~Ori~C, where $G_0$ is highest, and not in the more distant fields. Local conditions such as shielding, gas density, and geometry may cause field-to-field variations, but the overall pattern is consistent with top-down formation of C$_{60}$ from PAHs in regions of higher $G_0$. An alternative route, which we do not consider in the study, is the formation of C$_{60}$ from the photoprocessing of hydrogenated amorphous carbon \citep{Micelotta2012ApJ...761...35M}.

\subsection{The non-detection of \texorpdfstring{C$_{60}$}{C60} in the Orion Bar}\label{subsec:orionbar}

Interstellar C$_{60}$ is found predominantly in regions illuminated by B-type stars. The first detections in
photo-dissociation regions were in NGC~7023 and NGC~2023, illuminated by B-type stars
\citep{Sellgren2010ApJ...722L..54S}, and the highest C$_{60}$ abundance in the PDR sample of
\citet{Castellanos2014ApJ...794...83C} is in Ced~201, illuminated by the B9.5V star BD$+$69$^\circ$1231. In the
\textit{Spitzer} survey of 126 Herbig Ae/Be stars by \citet{Arun2023MNRAS.523.1601A}, C$_{60}$ is detected in nine,
all with B-type central stars. The association is not exclusive: C$_{60}$ in RCW~49 is powered by the O and
Wolf-Rayet stars of Westerlund~2 \citep{Castellanos2014ApJ...794...83C}, \textit{Spitzer} detected C$_{60}$ in the
``Veil'' region below the Orion Bar \citep{Rubin2011MNRAS.410.1320R,Boersma2012ApJ...753..168B}, and we report it
here north of the O7V star $\theta^1$~Ori~C. The spectral type of the illuminating star is therefore not by itself
the controlling factor.

The Orion Bar lies only $\sim$0.24~pc from $\theta^1$~Ori~C and is exposed to a stronger UV field
($G_0\simeq2.2$--$7.1\times10^4$; \citealt{Marconi1998A&A...330..696M,Peeters2024A&A...685A..74P}), whereas our
C$_{60}$-bearing fields lie 0.55--1.9~pc away, with $G_0\simeq2\times10^{2}$--$10^{3}$
\citep{Pabst2022A&A...658A..98P}. The PAHs in the Bar are also larger than in the HEFE fields, with
$N_{\rm C}=64$--67 from the charge--size grid \citep{Maragkoudakis2026A&A...709A..38M}, the size range from which
C$_{60}$ is expected to form by carbon loss \citep{Berne2015A&A...577A.133B}. The precursors and the energetic
photons are therefore both available in the Bar, yet the C$_{60}$ bands are not detected.

The 18.9~\micron\ region of the PDRs4All data is reported to be affected by residual artifacts \citep{Chown2024A&A...685A..75C}; the 7.0~\micron\ band is not affected by this, but is absent from the Bar template, while it is present in all five of our fields (see Figure~\ref{fig:c60_7um}). Relative to its PAH emission the Bar has steeper 19~\micron\
continuum than HEFE fields. Both fringing and rising continuum can reduce the detectability of the C$_{60}$ bands, and we do not rule out that they
contribute to the non-detection. Since the 16.4~\micron\ PAH band and the 18.9~\micron\ C$_{60}$ band lie on the
same rising continuum, we compare their ratio. Even if the entire residual feature near 18.9~\micron\ in the
templates (2.4--2.5\% of the continuum) were attributed to C$_{60}$, the implied $I_{18.9}/I_{16.4}$ in the atomic
PDR and at the dissociation front would be 0.19--0.30, below the mean of our five C$_{60}$ fields (0.47). On the other hand, at the mean C$_{60}$/PAH ratio of HEFE fields, the 18.9~\micron\ band at Atomic PDR in Orion Bar would reach 3.7--5.9\% of the continuum in these zones, and should be detectable.

If the C$_{60}$ in Orion were a pre-existing population inherited from the parent cloud, its emission would simply
scale with the UV excitation, and the Bar, the most strongly illuminated PDR in the region, would be the brightest
in C$_{60}$. This is the behaviour seen in NGC~7023, where the C$_{60}$ emission and abundance increase toward
HD~200775 \citep{Sellgren2010ApJ...722L..54S,Berne2012PNAS..109..401B}. The lower C$_{60}$/PAH ratio in the Bar or its absence instead suggests that C$_{60}$ is not uniformly distributed through the Orion cloud, and is consistent with its local formation from PAHs in the HEFE fields.

Our data do not establish why the Bar has no detectable C$_{60}$. One possibility is that its
dense PDR is continuously replenished with molecular gas as the ionization front advances
\citep{Goicoechea2016Natur.537..207G}, which would limit the time the PAHs spend exposed to UV photons, but
testing this is beyond the scope of this work.

%%%%%%%%%%%%%%%%%%%%%%%%%%%%%%%%%%%%%%%%%%%%%%%%%%%%%%%%%%%%%%
 
\section{Conclusions}

We used \textit{JWST} MIRI/MRS and NIRSpec/IFU observations to investigate PAHs and
fullerenes in 13 HEFE fields and toward d132--183. Our main results are:

\begin{itemize}

\item We detect the isolated 18.9~\micron\ C$_{60}$ band toward five fields:
d132--183, HOPS~56, HOPS~60, HOPS~73, and HOPS~108. The 7.0~\micron\
and 17.4~\micron\ features support the C$_{60}$ identification, but are affected by PAH contamination. 

\item The
18.9~\micron\ emission is spatially offset from the central targets and
traces externally irradiated nebular material.

\item PAH emission is ubiquitous across all 14 observed fields. The total PAH intensity
decreases with increasing projected distance from $\theta^1$~Ori~C,
consistent with declining external irradiation along the filament.

\item The C$_{60}$-bearing fields have lower 7.7/8.6 and higher 11.0/11.2
PAH intensity ratios than the other fields. Together with their 16.4 and
17.4~\micron\ emission, these ratios indicate a population of larger and
more ionized PAHs that are ideal precursors for C$_{60}$ formation.

\item C$_{60}$ bands are not detected in the Orion Bar data,
despite its stronger UV field and PAH emission. This contrast suggests that C$_{60}$ is not a uniformly inherited population whose emission simply increases with UV excitation, and is consistent with local C$_{60}$ formation in the HEFE fields through the photoprocessing of large PAHs.

\end{itemize}

These results are consistent with a top-down pathway in which UV processing
of large PAHs contributes to C$_{60}$ formation. Local conditions such as shielding and geometry may cause variations among the fields. 
%% Please use the acknowledgment and contribution environments. This will 
%% be anonomyized when the "anonymous" style option is used. 
\begin{acknowledgments}

This work is based on observations made with the NASA/ESA/CSA
James Webb Space Telescope. The data were obtained from the Mikulski
Archive for Space Telescopes at the Space Telescope Science Institute,
which is operated by the Association of Universities for Research in
Astronomy, Inc., under NASA contract NAS5-03127 for JWST. These
observations are associated with programs GO~5804 and GO~1741.

Support for S.T.M., R.G., D.W., D.A.N., and H.T. in program GO~5804
was provided by NASA through a grant from the Space Telescope Science
Institute, which is operated by the Association of Universities for
Research in Astronomy, Inc., under NASA contract NAS5-03127.

R.A. and A.Z. acknowledge support from the ANID--Millennium Science
Initiative Program--Center Code NCN2024\_001. R.A. acknowledges
support from ANID FONDECYT Postdoctorado grant 3260521. S.-Y.H.
acknowledges support from Academia Sinica, Taiwan, through grant
No.~AS-PD-1142-M02-2. P.N. is supported by a Warwick Prize Fellowship.

A.C.G. acknowledges support from the project ``Space Observations of
Proto-planetary Accretion Disc Evolution (SPADE)'' within the framework
of the ``PROgramma di RIcerca Spaziale di base (PRORIS),'' financed by
the Italian Ministry of University and Research (Ministero
dell'Universit\`a e della Ricerca; MUR), and from the Large Grant
INAF-2024 ``Spectral Key features of Young stellar objects:
Wind-Accretion LinKs Explored in the infraRed (SKYWALKER).''

Part of this research by M.N. was carried out at the Jet Propulsion
Laboratory, California Institute of Technology, under a contract with
the National Aeronautics and Space Administration
(80NM0018D0004).

This work has received funding from the European Research Council
(ERC) through the ERC Synergy Grant ECOGAL (grant 855130). Views and
opinions expressed are, however, those of the authors only and do not
necessarily reflect those of the European Union or the European
Research Council Executive Agency. Neither the European Union nor the
granting authority can be held responsible for them.

The National Radio Astronomy Observatory and Green Bank Observatory
are facilities of the U.S. National Science Foundation operated under
cooperative agreement by Associated Universities, Inc.

We acknowledge the use of Anthropic's Claude for language editing and
OpenAI's ChatGPT in the development of the JAFA package; the authors
bear sole responsibility for the scientific content of this manuscript.

\end{acknowledgments}

\section*{Data Availability}
The \textit{JWST} observations analyzed in this work are publicly available from the Mikulski Archive for Space Telescopes (MAST) at the Space Telescope Science Institute under programs GO~5804 and GO~1741. The specific observations analyzed can be accessed via
\dataset[doi:10.17909/jzr1-s322]
{https://doi.org/10.17909/jzr1-s322}.
All derived data products used in this study are available from the
corresponding author upon reasonable request.
\facilities{JWST (NIRCam, NIRSpec, MIRI)}

\software{Astropy \citep{Astropy2022ApJ...935..167A},
          pybaselines \citep{Erb2025pybaselines},
          Matplotlib \citep{2007CSE.....9...90H},
          NumPy \citep{2020Natur.585..357H},
          SciPy \citep{2020NatMe..17..261V},
          JAFA (R.~Arun et al., in prep.)}
 
\restartappendixnumbering
\appendix
\section[Construction of the 18.9 micron C60 maps]{Construction of the 18.9~\micron\ C$_{60}$ maps} \label{app:jafa}
 
The C$_{60}$ 18.9~\micron\ integrated-flux maps were generated from the
MIRI/MRS Channel~4 SHORT cubes using the \textit{JWST} Aromatic Feature Analyzer (JAFA;
\url{https://github.com/arunroyon/jafa}; R.~Arun et al., in prep.). For each spaxel, JAFA excluded invalid, flagged, or low-weight samples and estimated the continuum using the \texttt{pybaselines} \texttt{mor} algorithm with a 10-sample half-window. A cubic spline was fitted to the morphology-cleaned spectrum at 17.8, 18.0, 18.2, 18.4, 18.6, 19.2, 19.5,
19.8, 20.2, and 20.5~\micron. The continuum-subtracted residual was integrated over
18.75--19.15~\micron\ and multiplied by the
output-pixel solid angle, producing maps in
erg\,s$^{-1}$\,cm$^{-2}$\,pixel$^{-1}$.
 
JAFA retained pixels with at least 95\% valid coverage across the feature and continuum regions and a median relative \texttt{WMAP} of at least 0.25. A one-pixel border was masked to reduce edge artifacts. Negative integrated residuals were set to zero, and no signal-to-noise cut was applied. Statistical uncertainties were propagated from the cube uncertainties but exclude systematics from continuum placement and residual fringes.

\begin{figure*}[ht!]
\centering
\begin{subfigure}{0.42\textwidth}
    \centering
    \includegraphics[width=\textwidth]{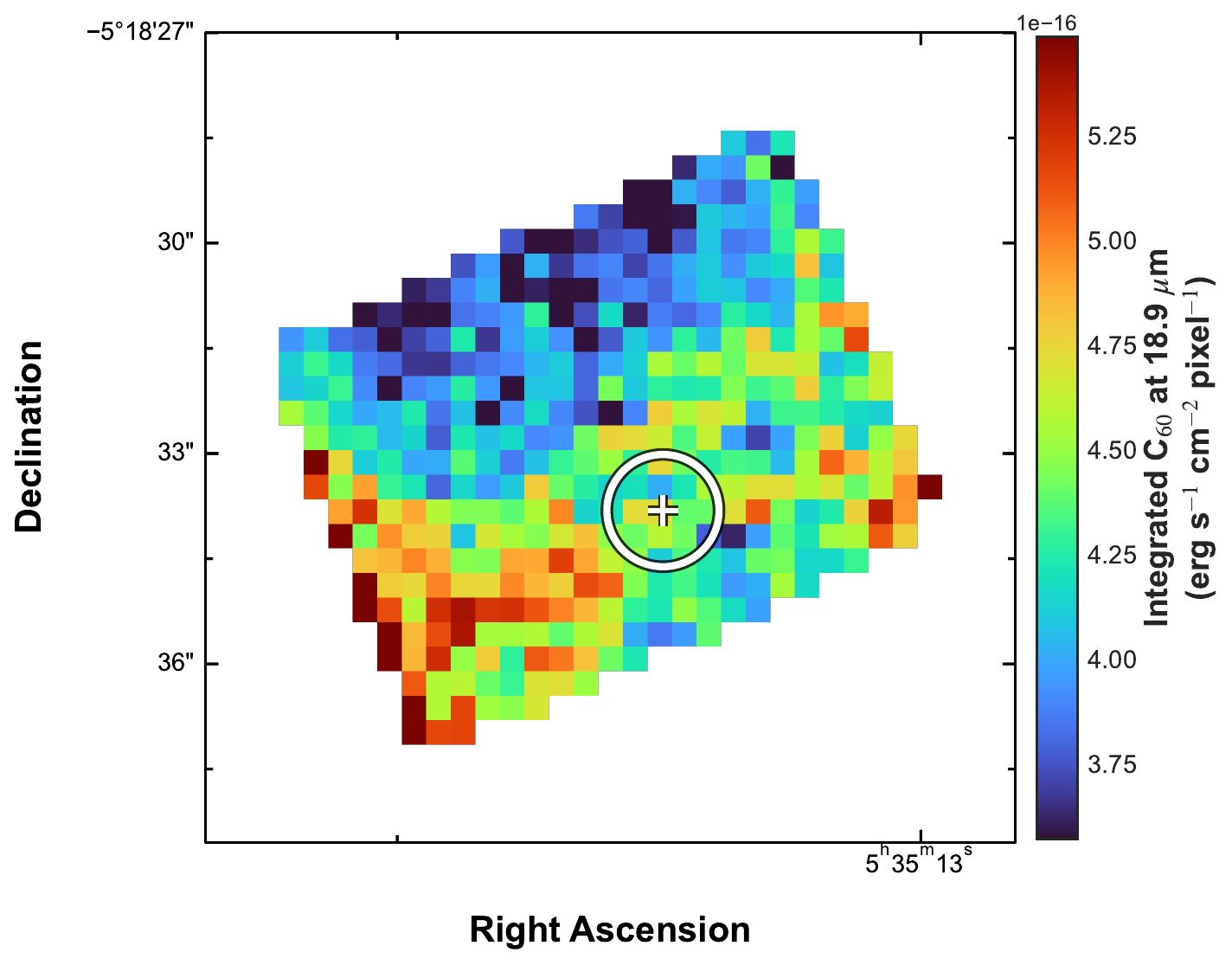}
    \caption{d132--183}
\end{subfigure}
\begin{subfigure}{0.42\textwidth}
    \centering
    \includegraphics[width=\textwidth]{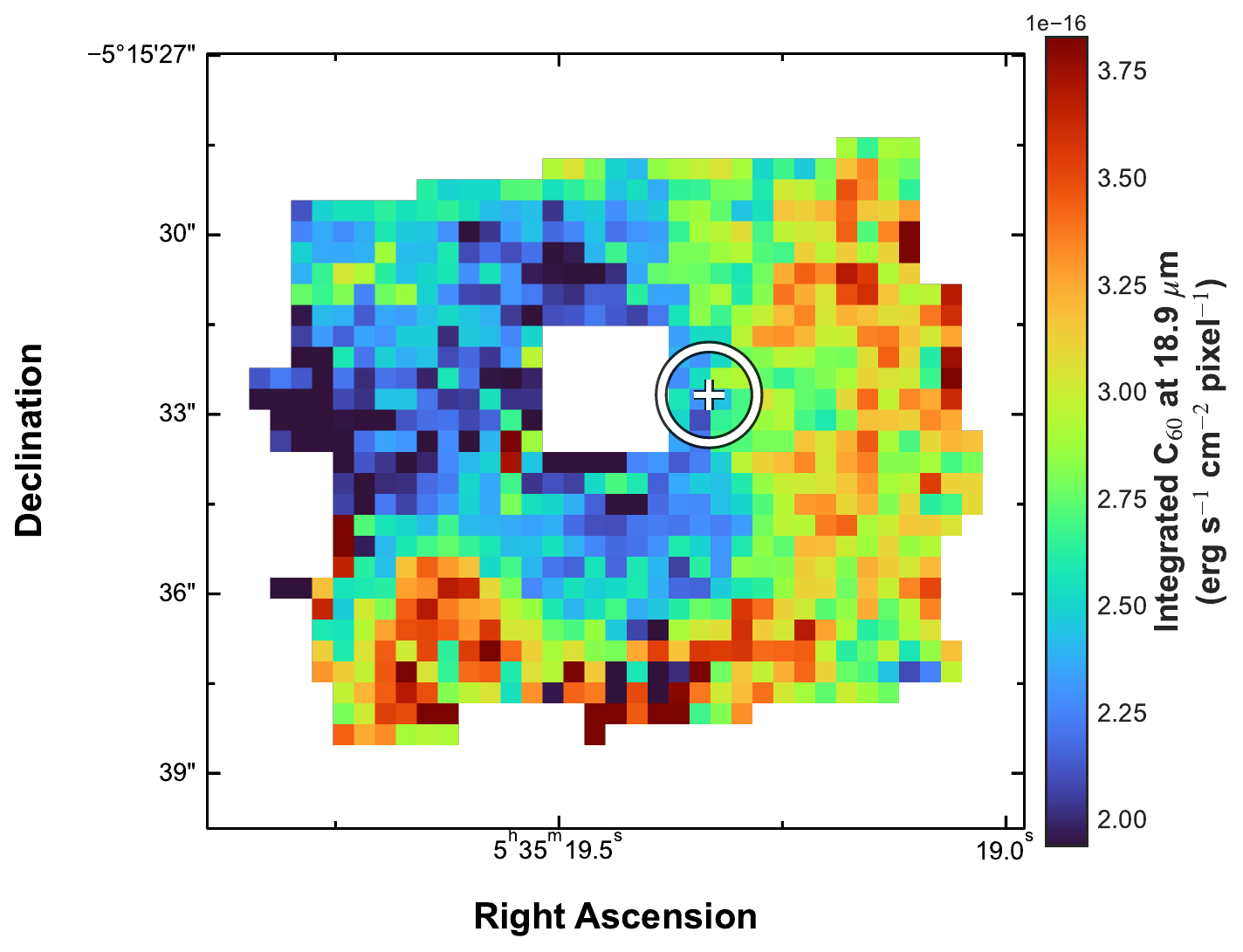}
    \caption{HOPS~56}
\end{subfigure}
\begin{subfigure}{0.42\textwidth}
    \centering
    \includegraphics[width=\textwidth]{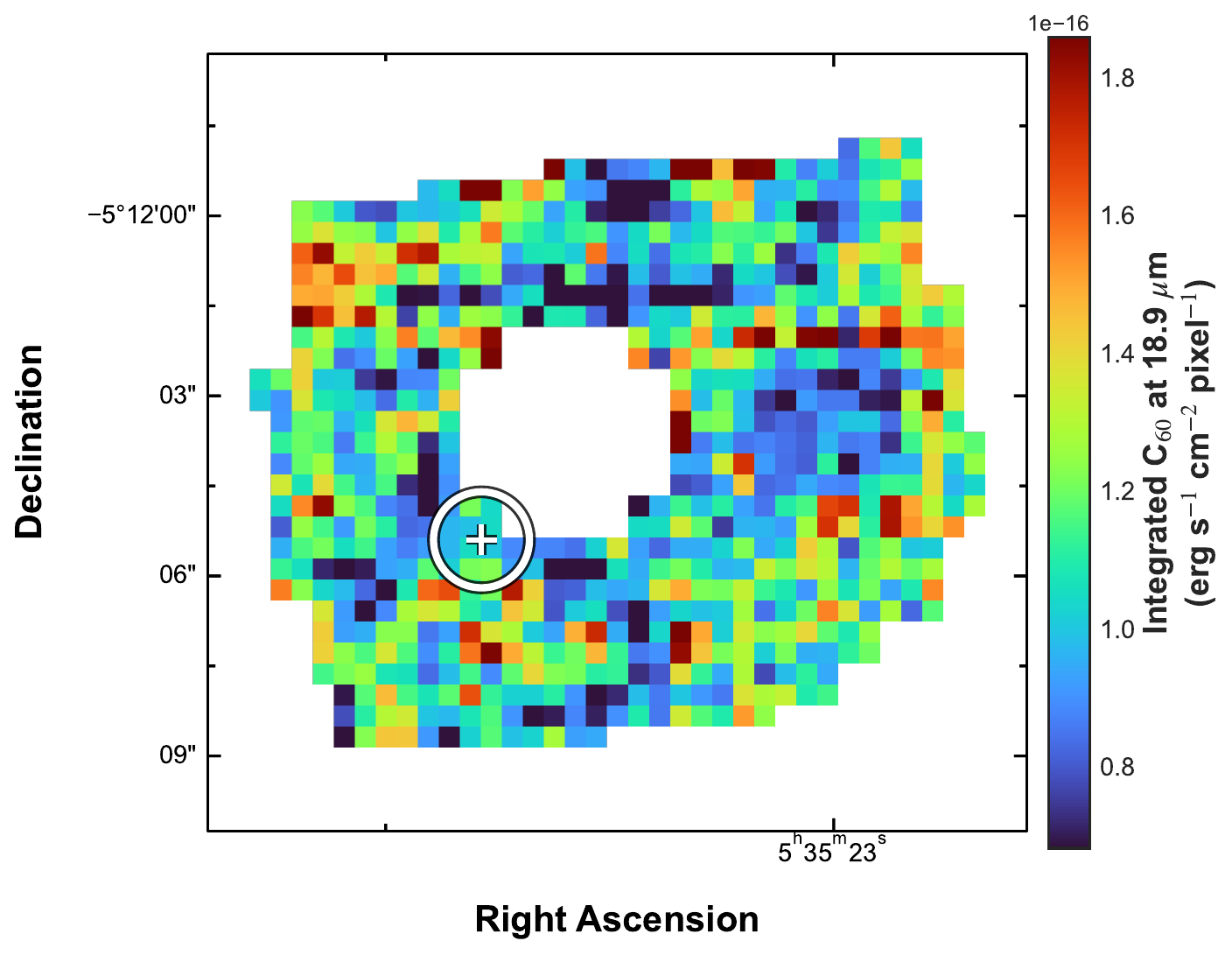}
    \caption{HOPS~60}
\end{subfigure}
\begin{subfigure}{0.42\textwidth}
    \centering
    \includegraphics[width=\textwidth]{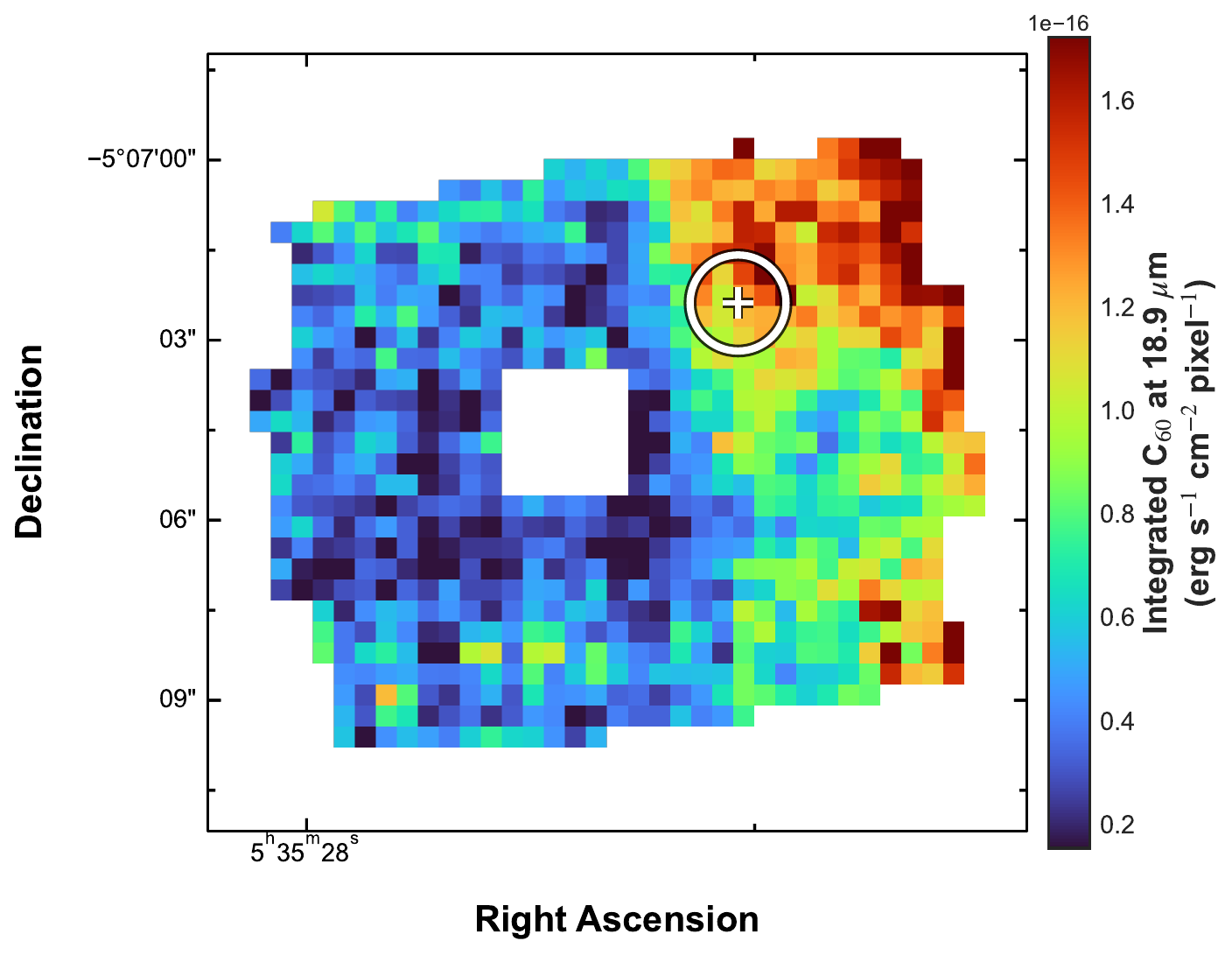}
    \caption{HOPS~73}
\end{subfigure}
\begin{subfigure}{0.42\textwidth}
    \centering
    \includegraphics[width=\textwidth]{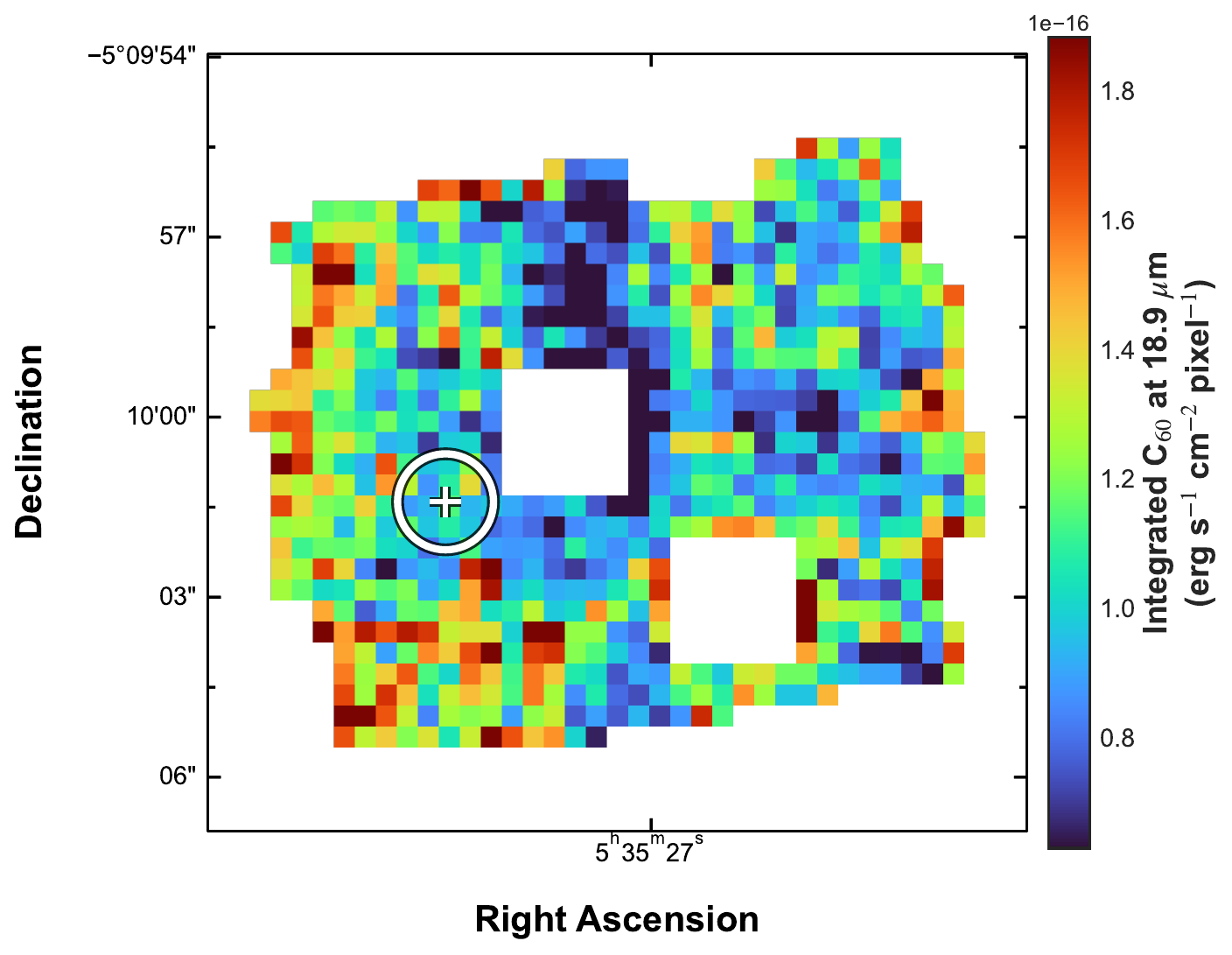}
    \caption{HOPS~108}
\end{subfigure}
\caption{JAFA continuum-subtracted 18.9~\micron\ C$_{60}$ maps for the five
regions with secure detection. The white circle marks the 0.8$''$ aperture centered on the cross symbol from which the spectra were extracted. The maps show the spatial location of the 18.9~\micron\ emission used to define the spectral extraction apertures. White square shapes in the figure are, masked protostellar/stellar sources.}
\label{fig:appendix_C60_maps}
\end{figure*}

\section{Spectrum extraction, processing and Band Intensities}\label{app:contsub}

The JAFA 18.9~\micron\ maps are used to select appropriate apertures for extracting spectra from the NIRSpec through Channel 4 Short cubes. The aperture positions and the adopted radius of 0.8" were not determined solely by the peak of the 18.9~\micron\ emission. For each source, the aperture was required to lie within the common valid spatial coverage of the NIRSpec IFU and all MIRI MRS sub-bands, while avoiding cube edges, the central protostar, and other compact sources in the field. For example, HOPS-56 contains multiple sources and has a relatively restricted MIRI Channel 1 Short footprint, whereas d132-183 has a particularly small NIRSpec field of view because it was not observed as a mosaic, unlike the HEFE observations. We therefore adopted the same 0.8"-radius aperture for every source as a compromise between achieving sufficient signal and maintaining valid common coverage, while also enabling a consistent comparison across the sample.
 
\begin{figure*}
\centering
\includegraphics[width=\linewidth]{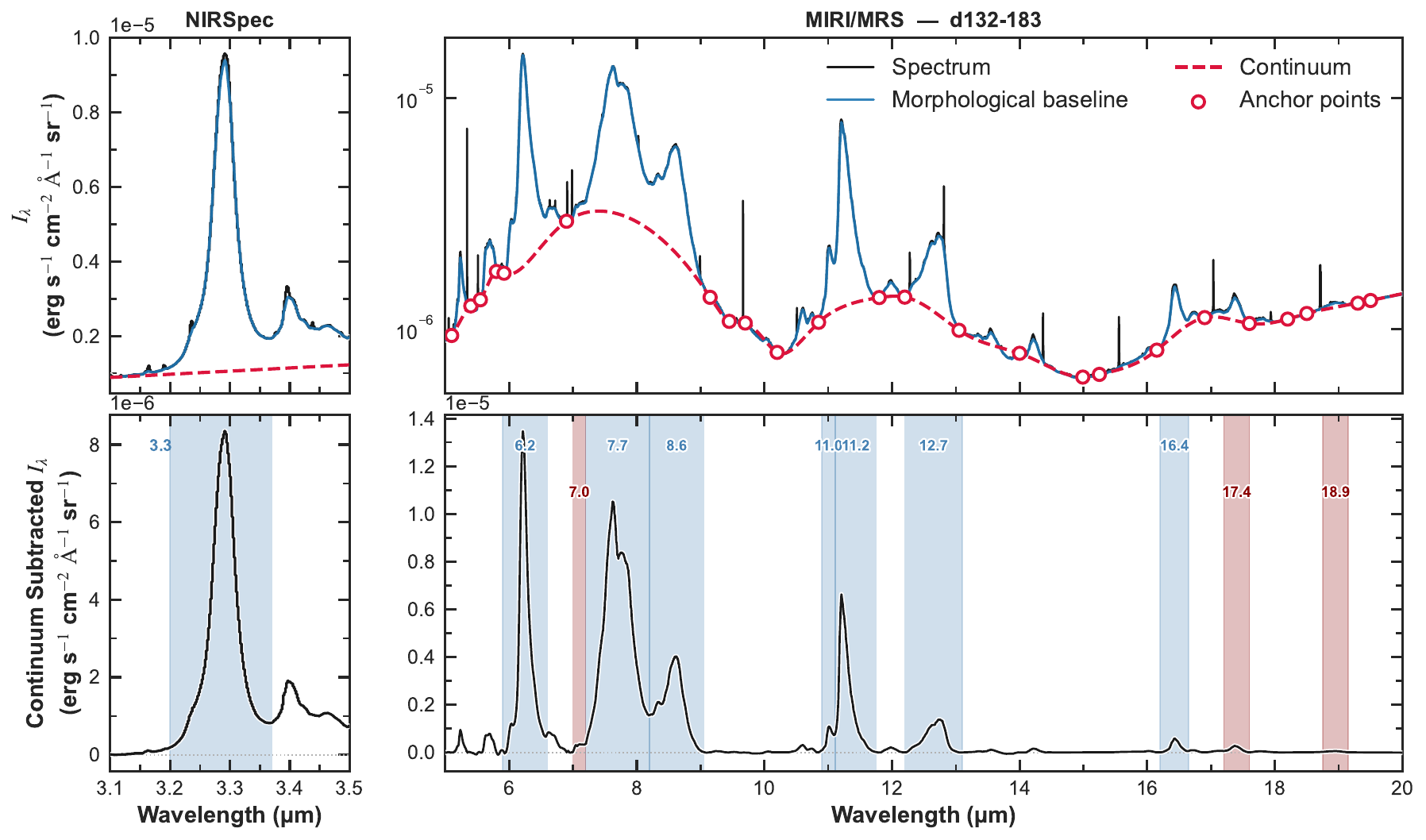}
\caption{Continuum subtraction and band integration for d132--183. \textit{Left:} NIRSpec around
the 3.3~\micron\ band. \textit{Right:} MIRI/MRS, 5--20~\micron. \textit{Top:} extracted spectrum
(black), the morphological baseline (blue) and the fitted continuum with its anchor points (red).
\textit{Bottom:} continuum-subtracted spectrum, with the integration ranges shaded in blue for
the PAH bands and red for the C$_{60}$ bands.}
\label{fig:contsub}
\end{figure*}

\begin{figure*}
    \centering
    \includegraphics[width=\linewidth]{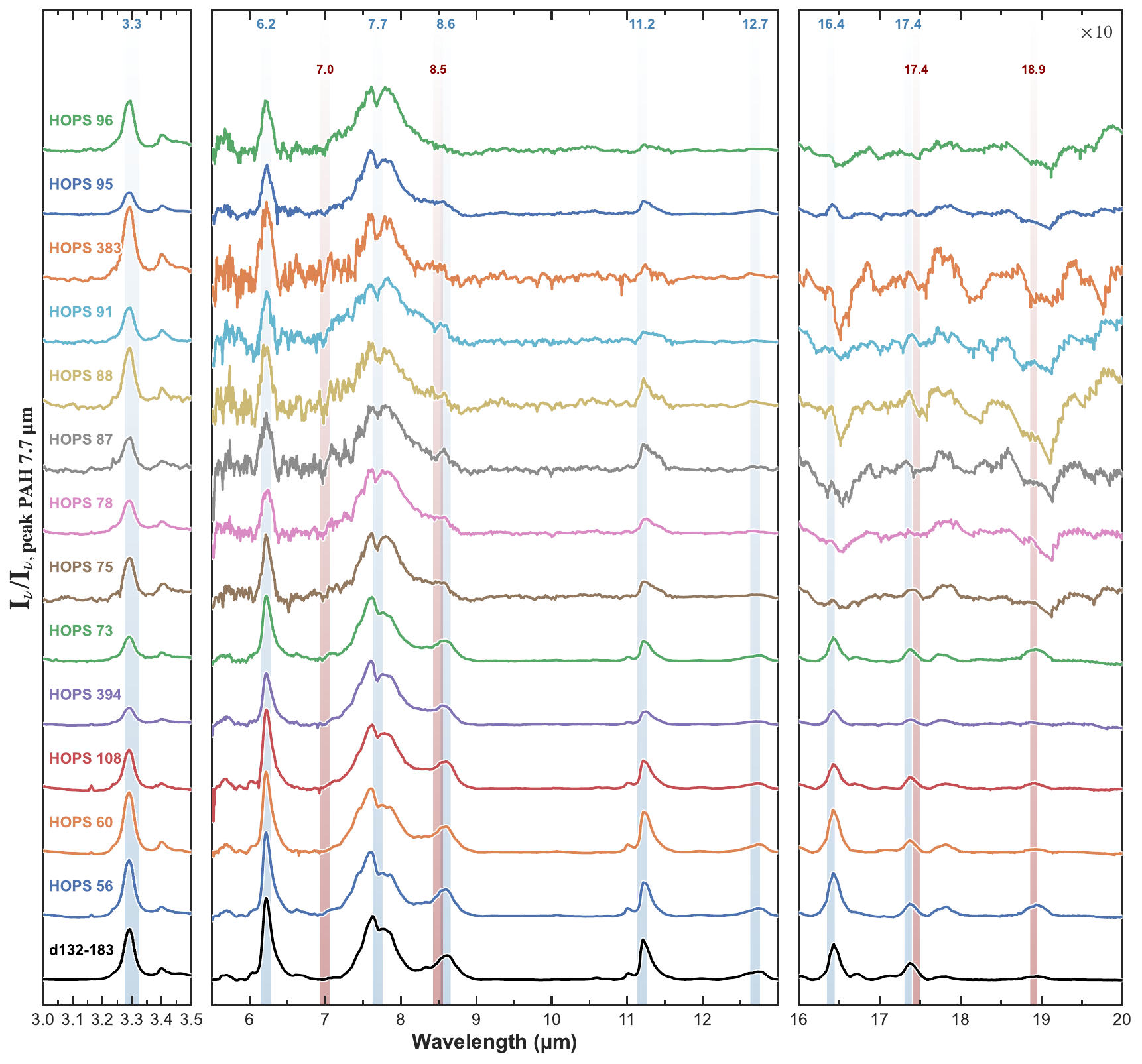}
    \caption{Continuum-subtracted spectra of all 14 fields, normalized to the 7.7~\micron\ PAH
    peak and offset by unity, ordered by projected distance from $\theta^1$~Ori~C with
    d132--183 at the bottom. Red shaded region marks the C$_{60}$ bands at 7.0, 8.5, 17.4 and
    18.9~\micron, and blue shaded region the PAH bands. The 16--20~\micron\ panel is scaled by a factor
    of 10.}
    \label{fig:1D_spectra}
\end{figure*}

The extracted and stitched spectra were continuum subtracted before the band intensities were measured,
following \citet{Arun2025AJ....170..196A} and \citet{Zhang2025ApJS..280....4Z}. For MIRI and NIRSpec, we first
computed a morphological baseline of the spectrum, using the \texttt{mor} algorithm of
\texttt{pybaselines} with a half-window of 10 channels, which follows the band profiles while
removing the narrow gas lines. In the case of MIRI, a cubic spline was then fitted through 26 anchor points sampled on
that baseline and chosen to lie away from emission features (4.95, 5.10, 5.40, 5.55, 5.80, 5.92,
6.90, 9.15, 9.45, 9.70, 10.20, 10.85, 11.80, 12.20, 13.05, 14.00, 14.99, 15.25, 16.15, 16.90,
17.60, 18.20, 18.50, 19.30, 19.50 and 20.30~\micron), and subtracted from the spectrum. For
NIRSpec the continuum is a linear fit over 3.05--3.07, 3.667--3.689 and 3.7068--3.720~\micron,
subtracted from the spectrum. Band intensities were then obtained by integrating the continuum subtracted spectra over the ranges listed in Table~\ref{tab:integration}. Intensity uncertainties were estimated from 5000 Monte Carlo realizations of each spectrum using wavelength-correlated empirical noise; in every iteration, the morphological baseline and continuum were recomputed using the same anchor points or continuum windows, and the bands were reintegrated over the same wavelength ranges. The Monte Carlo uncertainties were combined in quadrature with a 5\% absolute spectrophotometric calibration uncertainty for both instruments \citep{Law2025AJ....169...67L}. \citet{Zhang2025ApJS..280....4Z} decompose the 3.3 and 6.2~\micron\ regions into Gaussian
components; we instead integrate these two bands directly, as in
\citet{Arun2025AJ....170..196A}. The procedure is illustrated for d132--183 in
Figure~\ref{fig:contsub}. The 14 continuum subtracted spectra are shown in Figure \ref{fig:1D_spectra}. Table \ref{tab:appendix_pah_c60} lists the integrated intensities of PAH and C$_{60}$ bands.
 
\begin{table}[ht]
\centering
\caption{Integration ranges used for the band intensities.}
\label{tab:integration}
\begin{tabular}{lc}
\hline\hline
Band (\micron) & Range (\micron) \\
\hline
3.3  & 3.20--3.37 \\
6.2  & 5.90--6.60 \\
7.0  & 7.00--7.20 \\
7.7  & 7.20--8.20 \\
8.6  & 8.20--9.05 \\
11.0 & 10.90--11.11 \\
11.2 & 11.11--11.75 \\
12.7 & 12.20--13.10 \\
16.4 & 16.20--16.65 \\
17.4 & 17.20--17.60 \\
18.9 & 18.75--19.15 \\
\hline
\end{tabular}
\end{table}
 
\newpage
\begin{table*}[t]
\centering
\scriptsize
\setlength{\tabcolsep}{4pt}
\caption{Measured PAH and C$_{60}$ surface brightnesses for the off-source \textit{JWST} spectra, with
the J2000 coordinates of the 0.8$''$ extraction aperture. Values are given in units of
$10^{-5}\,\mathrm{erg}\,\mathrm{cm}^{-2}\,\mathrm{s}^{-1}\,\mathrm{sr}^{-1}$. Sources are ordered by projected distance from
$\theta^1$~Ori~C. Upper limits are $3\sigma$ values; a dash ($-$) marks bands that are not detected. 7.0 feature is heavily blended and not to be adopted as C$_{60}$ absolute flux.}
\label{tab:appendix_pah_c60}
\resizebox{\textwidth}{!}{%
\begin{tabular}{lccccccccccccc}
\hline\hline
Source & R.A. (J2000) & Dec. (J2000) & 3.3 & 6.2 & 7.0\textsuperscript{*} & 7.7 & 8.6 & 11.0 & 11.2 & 12.7 & 16.4 & 17.4 & 18.9 \\
& & & (PAH) & (PAH) & (C$_{60}$) & (PAH) & (PAH) & (PAH) & (PAH) & (PAH) & (PAH) & (PAH + C$_{60}$) & (C$_{60}$) \\
\hline
d132--183 & 05:35:13.25 & $-$05:18:33.8 & $462 \pm 23$ & $2488 \pm 116$ & $60 \pm 12$ & $5226 \pm 186$ & $1722 \pm 68$ & $136 \pm 5$ & $1267 \pm 39$ & $500 \pm 17$ & $99 \pm 3$ & $52.2 \pm 2.0$ & $14.3 \pm 1.3$ \\
HOPS~56 & 05:35:19.33 & $-$05:15:32.7 & $77 \pm 4$ & $382 \pm 139$ & $34 \pm 20$ & $858 \pm 161$ & $274 \pm 68$ & $25.7 \pm 2.0$ & $162 \pm 6$ & $66 \pm 3$ & $20.9 \pm 0.7$ & $5.3 \pm 0.3$ & $7.5 \pm 0.4$ \\
HOPS~60 & 05:35:23.39 & $-$05:12:05.4 & $83 \pm 4$ & $389 \pm 66$ & $27 \pm 14$ & $992 \pm 102$ & $315 \pm 65$ & $26.7 \pm 2.2$ & $228 \pm 8$ & $70 \pm 3$ & $20.8 \pm 0.8$ & $5.6 \pm 0.4$ & $2.0 \pm 0.3$ \\
HOPS~108 & 05:35:27.23 & $-$05:10:01.4 & $32.3 \pm 1.7$ & $210 \pm 142$ & $20 \pm 19$ & $637 \pm 159$ & $181 \pm 62$ & $13.6 \pm 0.8$ & $106 \pm 4$ & $28.7 \pm 1.4$ & $7.9 \pm 0.5$ & $3.0 \pm 0.3$ & $2.0 \pm 0.4$ \\
HOPS~394 & 05:35:23.88 & $-$05:07:51.2 & $9.7 \pm 0.5$ & $93 \pm 10$ & $10.5 \pm 1.2$ & $362 \pm 16$ & $87 \pm 9$ & $3.48 \pm 0.24$ & $31.4 \pm 1.1$ & $12.3 \pm 0.6$ & $2.15 \pm 0.22$ & $1.12 \pm 0.22$ & $<0.93$ \\
HOPS~73 & 05:35:27.52 & $-$05:07:02.4 & $14.7 \pm 0.8$ & $133 \pm 14$ & $13.6 \pm 2.7$ & $352 \pm 21$ & $88 \pm 10$ & $5.2 \pm 0.4$ & $43.5 \pm 1.5$ & $19.1 \pm 0.8$ & $4.1 \pm 0.3$ & $2.10 \pm 0.21$ & $3.4 \pm 0.5$ \\
HOPS~75 & 05:35:26.81 & $-$05:06:10.5 & $4.74 \pm 0.28$ & $21 \pm 4$ & $-$ & $102 \pm 8$ & $17 \pm 4$ & $<0.72$ & $9.4 \pm 0.7$ & $2.1 \pm 0.5$ & $-$ & $-$ & $-$ \\
HOPS~78 & 05:35:26.00 & $-$05:05:43.4 & $3.95 \pm 0.21$ & $12 \pm 5$ & $-$ & $79 \pm 6$ & $15 \pm 4$ & $<0.51$ & $6.6 \pm 0.5$ & $1.2 \pm 0.4$ & $-$ & $-$ & $-$ \\
HOPS~87 & 05:35:23.35 & $-$05:01:30.2 & $1.97 \pm 0.11$ & $11.0 \pm 2.8$ & $-$ & $47 \pm 7$ & $9 \pm 4$ & $<0.73$ & $7.0 \pm 0.7$ & $0.4 \pm 0.7$ & $-$ & $-$ & $-$ \\
HOPS~88 & 05:35:22.47 & $-$05:01:11.8 & $2.88 \pm 0.15$ & $7 \pm 4$ & $-$ & $36 \pm 11$ & $4 \pm 6$ & $-$ & $4.2 \pm 0.6$ & $0.9 \pm 0.4$ & $-$ & $-$ & $-$ \\
HOPS~91 & 05:35:19.09 & $-$05:00:51.8 & $2.82 \pm 0.15$ & $9 \pm 3$ & $-$ & $68 \pm 8$ & $14 \pm 6$ & $-$ & $3.2 \pm 0.8$ & $0.2 \pm 0.5$ & $-$ & $-$ & $-$ \\
HOPS~383 & 05:35:29.79 & $-$04:59:47.9 & $3.30 \pm 0.17$ & $8 \pm 7$ & $-$ & $27 \pm 10$ & $3 \pm 4$ & $-$ & $0.9 \pm 0.6$ & $0.9 \pm 0.5$ & $-$ & $-$ & $-$ \\
HOPS~95 & 05:35:34.21 & $-$04:59:49.9 & $3.95 \pm 0.20$ & $26 \pm 6$ & $-$ & $116 \pm 8$ & $18 \pm 5$ & $<0.77$ & $8.4 \pm 0.7$ & $3.8 \pm 0.5$ & $-$ & $-$ & $-$ \\
HOPS~96 & 05:35:29.72 & $-$04:58:46.1 & $4.98 \pm 0.26$ & $13 \pm 5$ & $-$ & $73 \pm 7$ & $3 \pm 6$ & $-$ & $0.9 \pm 0.7$ & $0.5 \pm 0.5$ & $-$ & $-$ & $-$ \\
\hline
\end{tabular}%
}

\end{table*}

%% For this sample we use BibTeX plus aasjournalv7.bst to generate the

\bibliography{APJL}

@ARTICLE{Allamandola1989ApJS...71..733A,
       author = {{Allamandola}, L.~J. and {Tielens}, A.~G.~G.~M. and {Barker}, J.~R.},
        title = "{Interstellar Polycyclic Aromatic Hydrocarbons: The Infrared Emission Bands, the Excitation/Emission Mechanism, and the Astrophysical Implications}",
      journal = {\apjs},
         year = 1989,
        month = dec,
       volume = {71},
        pages = {733},
          doi = {10.1086/191396},
       adsurl = {https://ui.adsabs.harvard.edu/abs/1989ApJS...71..733A}
}

@ARTICLE{Tielens2008ARA&A..46..289T,
       author = {{Tielens}, A.~G.~G.~M.},
        title = "{Interstellar polycyclic aromatic hydrocarbon molecules.}",
      journal = {\araa},
         year = 2008,
        month = sep,
       volume = {46},
        pages = {289-337},
          doi = {10.1146/annurev.astro.46.060407.145211},
       adsurl = {https://ui.adsabs.harvard.edu/abs/2008ARA&A..46..289T}
}

@ARTICLE{Werner2004ApJS..154..309W,
       author = {{Werner}, M.~W. and {Uchida}, K.~I. and {Sellgren}, K. and {Marengo}, M. and {Gordon}, K.~D. and {Morris}, P.~W. and {Houck}, J.~R. and {Stansberry}, J.~A.},
        title = "{New Infrared Emission Features and Spectral Variations in NGC 7023}",
      journal = {\apjs},
         year = 2004,
        month = sep,
       volume = {154},
       number = {1},
        pages = {309-314},
          doi = {10.1086/422413},
archivePrefix = {arXiv},
       eprint = {astro-ph/0407213},
 primaryClass = {astro-ph},
       adsurl = {https://ui.adsabs.harvard.edu/abs/2004ApJS..154..309W}
}

@ARTICLE{Smith2007ApJ...656..770S,
       author = {{Smith}, J.~D.~T. and {Draine}, B.~T. and {Dale}, D.~A. and {Moustakas}, J. and {Kennicutt}, Jr., R.~C. and {Helou}, G. and {Armus}, L. and {Roussel}, H. and {Sheth}, K. and {Bendo}, G.~J. and {Buckalew}, B.~A. and {Calzetti}, D. and {Engelbracht}, C.~W. and {Gordon}, K.~D. and {Hollenbach}, D.~J. and {Li}, A. and {Malhotra}, S. and {Murphy}, E.~J. and {Walter}, F.},
        title = "{The Mid-Infrared Spectrum of Star-forming Galaxies: Global Properties of Polycyclic Aromatic Hydrocarbon Emission}",
      journal = {\apj},
         year = 2007,
        month = feb,
       volume = {656},
       number = {2},
        pages = {770-791},
          doi = {10.1086/510549},
archivePrefix = {arXiv},
       eprint = {astro-ph/0610913},
 primaryClass = {astro-ph},
       adsurl = {https://ui.adsabs.harvard.edu/abs/2007ApJ...656..770S}
}

@ARTICLE{Arun2023MNRAS.523.1601A,
       author = {{Arun}, R. and {Mathew}, Blesson and {Manoj}, P. and {Maheswar}, G. and {Shridharan}, B. and {Kartha}, Sreeja S. and {Narang}, Mayank},
        title = "{Fullerenes in the circumstellar medium of Herbig Ae/Be stars: insights from the Spitzer mid-infrared spectral catalog}",
      journal = {\mnras},
         year = 2023,
        month = aug,
       volume = {523},
       number = {2},
        pages = {1601-1613},
          doi = {10.1093/mnras/stad1511},
archivePrefix = {arXiv},
       eprint = {2305.09491},
 primaryClass = {astro-ph.SR},
       adsurl = {https://ui.adsabs.harvard.edu/abs/2023MNRAS.523.1601A}
}

@ARTICLE{Boersma2010A&A...511A..32B,
       author = {{Boersma}, C. and {Bauschlicher}, C.~W. and {Allamandola}, L.~J. and {Ricca}, A. and {Peeters}, E. and {Tielens}, A.~G.~G.~M.},
        title = "{The 15-20 {\ensuremath{\mu}}m PAH emission features: probes of individual PAHs?}",
      journal = {\aap},
         year = 2010,
        month = feb,
       volume = {511},
          eid = {A32},
        pages = {A32},
          doi = {10.1051/0004-6361/200912714},
       adsurl = {https://ui.adsabs.harvard.edu/abs/2010A&A...511A..32B}
}

@ARTICLE{Peeters2012ApJ...747...44P,
       author = {{Peeters}, Els and {Tielens}, Alexander G.~G.~M. and {Allamandola}, Louis J. and {Wolfire}, Mark G.},
        title = "{The 15-20 {\ensuremath{\mu}}m Emission in the Reflection Nebula NGC 2023}",
      journal = {\apj},
         year = 2012,
        month = mar,
       volume = {747},
       number = {1},
          eid = {44},
        pages = {44},
          doi = {10.1088/0004-637X/747/1/44},
archivePrefix = {arXiv},
       eprint = {1112.3386},
 primaryClass = {astro-ph.GA},
       adsurl = {https://ui.adsabs.harvard.edu/abs/2012ApJ...747...44P}
}

@ARTICLE{Berne2012PNAS..109..401B,
       author = {{Bern{\'e}}, Olivier and {Tielens}, Alexander G.~G.~M.},
        title = "{Formation of buckminsterfullerene (C60) in interstellar space}",
      journal = {Proceedings of the National Academy of Science},
         year = 2012,
        month = jan,
       volume = {109},
        pages = {401-406},
          doi = {10.1073/pnas.1114207108},
archivePrefix = {arXiv},
       eprint = {1111.0839},
 primaryClass = {astro-ph.GA},
       adsurl = {https://ui.adsabs.harvard.edu/abs/2012PNAS..109..401B}
}

@ARTICLE{Cami2010Sci...329.1180C,
       author = {{Cami}, Jan and {Bernard-Salas}, Jeronimo and {Peeters}, Els and {Malek}, Sarah Elizabeth},
        title = "{Detection of C$_{60}$ and C$_{70}$ in a Young Planetary Nebula}",
      journal = {Science},
         year = 2010,
        month = sep,
       volume = {329},
       number = {5996},
        pages = {1180},
          doi = {10.1126/science.1192035},
       adsurl = {https://ui.adsabs.harvard.edu/abs/2010Sci...329.1180C}
}

@ARTICLE{Sellgren2010ApJ...722L..54S,
       author = {{Sellgren}, Kris and {Werner}, Michael W. and {Ingalls}, James G. and {Smith}, J.~D.~T. and {Carleton}, T.~M. and {Joblin}, Christine},
        title = "{C$_{60}$ in Reflection Nebulae}",
      journal = {\apjl},
         year = 2010,
        month = oct,
       volume = {722},
       number = {1},
        pages = {L54-L57},
          doi = {10.1088/2041-8205/722/1/L54},
archivePrefix = {arXiv},
       eprint = {1009.0539},
 primaryClass = {astro-ph.GA},
       adsurl = {https://ui.adsabs.harvard.edu/abs/2010ApJ...722L..54S}
}

@ARTICLE{Roberts2012MNRAS.421.3277R,
       author = {{Roberts}, Kyle R.~G. and {Smith}, Keith T. and {Sarre}, Peter J.},
        title = "{Detection of C$_{60}$ in embedded young stellar objects, a Herbig Ae/Be star and an unusual post-asymptotic giant branch star}",
      journal = {\mnras},
         year = 2012,
        month = apr,
       volume = {421},
       number = {4},
        pages = {3277-3285},
          doi = {10.1111/j.1365-2966.2012.20552.x},
archivePrefix = {arXiv},
       eprint = {1201.3542},
 primaryClass = {astro-ph.GA},
       adsurl = {https://ui.adsabs.harvard.edu/abs/2012MNRAS.421.3277R}
}

@ARTICLE{IglesiasGroth2019MNRAS.489.1509I,
       author = {{Iglesias-Groth}, S.},
        title = "{Fullerenes in the IC 348 star cluster of the Perseus molecular cloud}",
      journal = {\mnras},
         year = 2019,
        month = oct,
       volume = {489},
       number = {2},
        pages = {1509-1518},
          doi = {10.1093/mnras/stz1854},
archivePrefix = {arXiv},
       eprint = {1901.02281},
 primaryClass = {astro-ph.SR},
       adsurl = {https://ui.adsabs.harvard.edu/abs/2019MNRAS.489.1509I}
}

@ARTICLE{Arun2025MNRAS.543.3214A,
       author = {{Arun}, R. and {Prasoon}, S.~A. and {Mathew}, Blesson and {Akhila}, D. and {Banerjee}, Gourav and {Shridharan}, B. and {Maheswar}, G. and {Surya}, Arun},
        title = "{Discovery of fullerenes in the shell of candidate luminous blue variable WRAY 16-232}",
      journal = {\mnras},
         year = 2025,
        month = nov,
       volume = {543},
       number = {4},
        pages = {3214-3228},
          doi = {10.1093/mnras/staf1676},
archivePrefix = {arXiv},
       eprint = {2509.23264},
 primaryClass = {astro-ph.SR},
       adsurl = {https://ui.adsabs.harvard.edu/abs/2025MNRAS.543.3214A}
}

@ARTICLE{Kounkel2018AJ....156...84K,
       author = {{Kounkel}, Marina and {Covey}, Kevin and {Su{\'a}rez}, Genaro and {Rom{\'a}n-Z{\'u}{\~n}iga}, Carlos and {Hernandez}, Jesus and {Stassun}, Keivan and {Jaehnig}, Karl O. and {Feigelson}, Eric D. and {Pe{\~n}a Ram{\'\i}rez}, Karla and {Roman-Lopes}, Alexandre and {Da Rio}, Nicola and {Stringfellow}, Guy S. and {Kim}, J. Serena and {Borissova}, Jura and {Fern{\'a}ndez-Trincado}, Jos{\'e} G. and {Burgasser}, Adam and {Garc{\'\i}a-Hern{\'a}ndez}, D.~A. and {Zamora}, Olga and {Pan}, Kaike and {Nitschelm}, Christian},
        title = "{The APOGEE-2 Survey of the Orion Star-forming Complex. II. Six-dimensional Structure}",
      journal = {\aj},
         year = 2018,
        month = sep,
       volume = {156},
       number = {3},
          eid = {84},
        pages = {84},
          doi = {10.3847/1538-3881/aad1f1},
archivePrefix = {arXiv},
       eprint = {1805.04649},
 primaryClass = {astro-ph.SR},
       adsurl = {https://ui.adsabs.harvard.edu/abs/2018AJ....156...84K}
}

@ARTICLE{Tobin2020ApJ...890..130T,
       author = {{Tobin}, John J. and {Sheehan}, Patrick D. and {Megeath}, S. Thomas and {D{\'\i}az-Rodr{\'\i}guez}, Ana Karla and {Offner}, Stella S.~R. and {Murillo}, Nadia M. and {van 't Hoff}, Merel L.~R. and {van Dishoeck}, Ewine F. and {Osorio}, Mayra and {Anglada}, Guillem and {Furlan}, Elise and {Stutz}, Amelia M. and {Reynolds}, Nickalas and {Karnath}, Nicole and {Fischer}, William J. and {Persson}, Magnus and {Looney}, Leslie W. and {Li}, Zhi-Yun and {Stephens}, Ian and {Chandler}, Claire J. and {Cox}, Erin and {Dunham}, Michael M. and {Tychoniec}, {\L}ukasz and {Kama}, Mihkel and {Kratter}, Kaitlin and {Kounkel}, Marina and {Mazur}, Brian and {Maud}, Luke and {Patel}, Lisa and {Perez}, Laura and {Sadavoy}, Sarah I. and {Segura-Cox}, Dominique and {Sharma}, Rajeeb and {Stephenson}, Brian and {Watson}, Dan M. and {Wyrowski}, Friedrich},
        title = "{The VLA/ALMA Nascent Disk and Multiplicity (VANDAM) Survey of Orion Protostars. II. A Statistical Characterization of Class 0 and Class I Protostellar Disks}",
      journal = {\apj},
         year = 2020,
        month = feb,
       volume = {890},
       number = {2},
          eid = {130},
        pages = {130},
          doi = {10.3847/1538-4357/ab6f64},
archivePrefix = {arXiv},
       eprint = {2001.04468},
 primaryClass = {astro-ph.GA},
       adsurl = {https://ui.adsabs.harvard.edu/abs/2020ApJ...890..130T}
}

@ARTICLE{Tielens1993Sci...262...86T,
       author = {{Tielens}, A.~G.~G.~M. and {Meixner}, M.~M. and {van der Werf}, P.~P. and {Bregman}, J. and {Tauber}, J.~A. and {Stutzki}, J. and {Rank}, D.},
        title = "{Anatomy of the Photodissociation Region in the Orion Bar}",
      journal = {Science},
         year = 1993,
        month = oct,
       volume = {262},
       number = {5130},
        pages = {86-89},
          doi = {10.1126/science.262.5130.86},
       adsurl = {https://ui.adsabs.harvard.edu/abs/1993Sci...262...86T}
}

@ARTICLE{Goicoechea2016Natur.537..207G,
       author = {{Goicoechea}, Javier R. and {Pety}, J{\'e}r{\^o}me and {Cuadrado}, Sara and {Cernicharo}, Jos{\'e} and {Chapillon}, Edwige and {Fuente}, Asunci{\'o}n and {Gerin}, Maryvonne and {Joblin}, Christine and {Marcelino}, Nuria and {Pilleri}, Paolo},
        title = "{Compression and ablation of the photo-irradiated molecular cloud the Orion Bar}",
      journal = {\nat},
         year = 2016,
        month = sep,
       volume = {537},
       number = {7619},
        pages = {207-209},
          doi = {10.1038/nature18957},
archivePrefix = {arXiv},
       eprint = {1608.06173},
 primaryClass = {astro-ph.GA},
       adsurl = {https://ui.adsabs.harvard.edu/abs/2016Natur.537..207G}
}

@ARTICLE{Chown2024A&A...685A..75C,
       author = {{Chown}, Ryan and {Sidhu}, Ameek and {Peeters}, Els and {Tielens}, Alexander G.~G.~M. and {Cami}, Jan and {Bern{\'e}}, Olivier and {Habart}, Emilie and {Alarc{\'o}n}, Felipe and {Canin}, Am{\'e}lie and {Schroetter}, Ilane and {Trahin}, Boris and {Van De Putte}, Dries and {Abergel}, Alain and {Bergin}, Edwin A. and {Bernard-Salas}, Jeronimo and {Boersma}, Christiaan and {Bron}, Emeric and {Cuadrado}, Sara and {Dartois}, Emmanuel and {Dicken}, Daniel and {El-Yajouri}, Meriem and {Fuente}, Asunci{\'o}n and {Goicoechea}, Javier R. and {Gordon}, Karl D. and {Issa}, Lina and {Joblin}, Christine and {Kannavou}, Olga and {Khan}, Baria and {Lacinbala}, Ozan and {Languignon}, David and {Le Gal}, Romane and {Maragkoudakis}, Alexandros and {Meshaka}, Raphael and {Okada}, Yoko and {Onaka}, Takashi and {Pasquini}, Sofia and {Pound}, Marc W. and {Robberto}, Massimo and {R{\"o}llig}, Markus and {Schefter}, Bethany and {Schirmer}, Thi{\'e}baut and {Vicente}, S{\'\i}lvia and {Wolfire}, Mark G. and {Zannese}, Marion and {Aleman}, Isabel and {Allamandola}, Louis and {Auchettl}, Rebecca and {Baratta}, Giuseppe Antonio and {Bejaoui}, Salma and {Bera}, Partha P. and {Black}, John H. and {Boulanger}, Fran{\c{c}}ois and {Bouwman}, Jordy and {Brandl}, Bernhard and {Brechignac}, Philippe and {Br{\"u}nken}, Sandra and {Buragohain}, Mridusmita and {Burkhardt}, Andrew and {Candian}, Alessandra and {Cazaux}, St{\'e}phanie and {Cernicharo}, Jose and {Chabot}, Marin and {Chakraborty}, Shubhadip and {Champion}, Jason and {Colgan}, Sean W.~J. and {Cooke}, Ilsa R. and {Coutens}, Audrey and {Cox}, Nick L.~J. and {Demyk}, Karine and {Meyer}, Jennifer Donovan and {Foschino}, Sacha and {Garc{\'\i}a-Lario}, Pedro and {Gavilan}, Lisseth and {Gerin}, Maryvonne and {Gottlieb}, Carl A. and {Guillard}, Pierre and {Gusdorf}, Antoine and {Hartigan}, Patrick and {He}, Jinhua and {Herbst}, Eric and {Hornekaer}, Liv and {J{\"a}ger}, Cornelia and {Janot-Pacheco}, Eduardo and {Kaufman}, Michael and {Kemper}, Francisca and {Kendrew}, Sarah and {Kirsanova}, Maria S. and {Klaassen}, Pamela and {Kwok}, Sun and {Labiano}, {\'A}lvaro and {Lai}, Thomas S. -Y. and {Lee}, Timothy J. and {Lefloch}, Bertrand and {Le Petit}, Franck and {Li}, Aigen and {Linz}, Hendrik and {Mackie}, Cameron J. and {Madden}, Suzanne C. and {Mascetti}, Jo{\"e}lle and {McGuire}, Brett A. and {Merino}, Pablo and {Micelotta}, Elisabetta R. and {Misselt}, Karl and {Morse}, Jon A. and {Mulas}, Giacomo and {Neelamkodan}, Naslim and {Ohsawa}, Ryou and {Omont}, Alain and {Paladini}, Roberta and {Palumbo}, Maria Elisabetta and {Pathak}, Amit and {Pendleton}, Yvonne J. and {Petrignani}, Annemieke and {Pino}, Thomas and {Puga}, Elena and {Rangwala}, Naseem and {Rapacioli}, Mathias and {Ricca}, Alessandra and {Roman-Duval}, Julia and {Roser}, Joseph and {Roueff}, Evelyne and {Rouill{\'e}}, Ga{\"e}l and {Salama}, Farid and {Sales}, Dinalva A. and {Sandstrom}, Karin and {Sarre}, Peter and {Sciamma-O'Brien}, Ella and {Sellgren}, Kris and {Shenoy}, Sachindev S. and {Teyssier}, David and {Thomas}, Richard D. and {Togi}, Aditya and {Verstraete}, Laurent and {Witt}, Adolf N. and {Wootten}, Alwyn and {Zettergren}, Henning and {Zhang}, Yong and {Zhang}, Ziwei E. and {Zhen}, Junfeng},
        title = "{PDRs4All. IV. An embarrassment of riches: Aromatic infrared bands in the Orion Bar}",
      journal = {\aap},
         year = 2024,
        month = may,
       volume = {685},
          eid = {A75},
        pages = {A75},
          doi = {10.1051/0004-6361/202346662},
archivePrefix = {arXiv},
       eprint = {2308.16733},
 primaryClass = {astro-ph.GA},
       adsurl = {https://ui.adsabs.harvard.edu/abs/2024A&A...685A..75C}
}

@ARTICLE{Pabst2020A&A...639A...2P,
       author = {{Pabst}, C.~H.~M. and {Goicoechea}, J.~R. and {Teyssier}, D. and {Bern{\'e}}, O. and {Higgins}, R.~D. and {Chambers}, E.~T. and {Kabanovic}, S. and {G{\"u}sten}, R. and {Stutzki}, J. and {Tielens}, A.~G.~G.~M.},
        title = "{Expanding bubbles in Orion A: [C II] observations of M 42, M 43, and NGC 1977}",
      journal = {\aap},
         year = 2020,
        month = jul,
       volume = {639},
          eid = {A2},
        pages = {A2},
          doi = {10.1051/0004-6361/202037560},
archivePrefix = {arXiv},
       eprint = {2005.03917},
 primaryClass = {astro-ph.GA},
       adsurl = {https://ui.adsabs.harvard.edu/abs/2020A&A...639A...2P}
}

@ARTICLE{Bock2026ApJ...999..139B,
       author = {{Bock}, James J. and {Aboobaker}, Asad M. and {Adamo}, Joseph and {Akeson}, Rachel and {Alred}, John M. and {Alibay}, Farah and {Ashby}, Matthew L.~N. and {Bach}, Yoonsoo P. and {Bleem}, Lindsey E. and {Bolton}, Douglas and {Braun}, David F. and {Bruton}, Sean and {Bryan}, Sean A. and {Chang}, Tzu-Ching and {Chen}, Shuang-Shuang and {Cheng}, Yun-Ting and {Cheshire}, IV, James R. and {Chiang}, Yi-Kuan and {Choppin de Janvry}, Jean and {Condon}, Samuel and {Cook}, Walter R. and {Cooray}, Asantha and {Crill}, Brendan P. and {Cukierman}, Ari J. and {Dor{\'e}}, Olivier and {Dowell}, C. Darren and {Dubois-Felsmann}, Gregory P. and {Eifler}, Tim and {Everett}, Spencer and {Fabinsky}, Beth E. and {Faisst}, Andreas L. and {Fanson}, James L. and {Farrington}, Allen H. and {Fatahi}, Tamim and {Fazar}, Candice M. and {Feder}, Richard M. and {Frater}, Eric H. and {Grasshorn Gebhardt}, Henry S. and {Giri}, Utkarsh and {Goldina}, Tatiana and {Gorjian}, Varoujan and {Habib}, Salman and {Hart}, William G. and {Heinrich}, Chen and {Hora}, Joseph L. and {Huai}, Zhaoyu and {Hui}, Howard and {Jo}, Young-Soo and {Jeong}, Woong-Seob and {Kang}, Jae Hwan and {Kang}, Miju and {Kecman}, Branislav and {Kim}, Chul-Hwan and {Kim}, Jaeyeong and {Kim}, Minjin and {Kim}, Young-Jun and {Kim}, Yongjung and {Kirkpatrick}, J. Davy and {Kobayashi}, Yosuke and {Korngut}, Phil M. and {Krause}, Elisabeth and {Lee}, Bomee and {Lee}, Ho-Gyu and {Lee}, Jae-Joon and {Lee}, Jeong-Eun and {Lisse}, Carey M. and {Mariani}, Giacomo and {Masters}, Daniel C. and {Mauskopf}, Philip D. and {Melnick}, Gary J. and {Minasyan}, Mary H. and {Mirocha}, Jordan and {Miyasaka}, Hiromasa and {Moore}, Anne and {Moore}, Bradley D. and {Murgia}, Giulia and {Naylor}, Bret J. and {Nelson}, Christina and {Nguyen}, Chi H. and {Nguyen}, Hien T. and {Noh}, Jinyoung K. and {Padin}, Stephen and {Paladini}, Roberta and {Park}, Sung-Joon and {Penanen}, Konstantin I. and {Putnam}, Dustin S. and {Pyo}, Jeonghyun and {Ramachandra}, Nesar and {Ramanathan}, Keshav and {Rustamkulov}, Zafar and {Reiley}, Daniel J. and {Rice}, Eric B. and {Rocca}, Jennifer M. and {Seok}, Ji Yeon and {Smith}, Roger and {Stober}, Jeremy and {Susca}, Sara and {Teplitz}, Harry I. and {Thelen}, Michael P. and {Tolls}, Volker and {Torrini}, Gabriela and {Trangsrud}, Amy R. and {Unwin}, Stephen and {Velicheti}, Phani and {Wang}, Pao-Yu and {Wen}, Robin Y. and {Werner}, Michael W. and {Williams}, Abby E. and {Williamson}, Ross and {Wincentsen}, James and {Windhorst}, Rogier A. and {Yang}, Soung-Chul and {Yang}, Yujin and {Zemcov}, Michael},
        title = "{The SPHEREx Satellite Mission}",
      journal = {\apj},
         year = 2026,
        month = mar,
       volume = {999},
       number = {1},
          eid = {139},
        pages = {139},
          doi = {10.3847/1538-4357/ae2be2},
archivePrefix = {arXiv},
       eprint = {2511.02985},
 primaryClass = {astro-ph.IM},
       adsurl = {https://ui.adsabs.harvard.edu/abs/2026ApJ...999..139B}
}

@ARTICLE{Murgia2026ApJ..1004..176M,
       author = {{Murgia}, Giulia and {Cukierman}, Ari J. and {Hensley}, Brandon S. and {Ashby}, Matthew L.~N. and {Bock}, James J. and {Chang}, Tzu-Ching and {Chen}, Shuang-Shuang and {Cheng}, Yun-Ting and {Chiang}, Yi-Kuan and {Cooray}, Asantha and {Crill}, Brendan P. and {Dor{\'e}}, Olivier and {Dowell}, C. Darren and {Faisst}, Andreas L. and {Hora}, Joseph L. and {Hui}, Howard and {Kang}, Miju and {Kang}, Jae Hwan and {Korngut}, Phil M. and {Lee}, Dennis and {Lee}, Jeong-Eun and {Lee}, Bomee and {Lisse}, Carey M. and {Masters}, Daniel C. and {Melnick}, Gary J. and {Minasyan}, Mary H. and {Nguyen}, Chi H. and {Paladini}, Roberta and {Tolls}, Volker and {Wen}, Robin Y. and {Werner}, Michael W. and {Zemcov}, Michael},
        title = "{SPHEREx Mapping of Diffuse PAH and H II Emission in the Galactic Plane}",
      journal = {\apj},
         year = 2026,
        month = jun,
       volume = {1004},
       number = {2},
          eid = {176},
        pages = {176},
          doi = {10.3847/1538-4357/ae734b},
archivePrefix = {arXiv},
       eprint = {2603.23620},
 primaryClass = {astro-ph.GA},
       adsurl = {https://ui.adsabs.harvard.edu/abs/2026ApJ..1004..176M}
}

@ARTICLE{Rubin2011MNRAS.410.1320R,
       author = {{Rubin}, Robert H. and {Simpson}, Janet P. and {O'Dell}, C.~R. and {McNabb}, Ian A. and {Colgan}, Sean W.~J. and {Zhuge}, Scott Y. and {Ferland}, Gary J. and {Hidalgo}, Sergio A.},
        title = "{Spitzer reveals what is behind Orion's Bar}",
      journal = {\mnras},
         year = 2011,
        month = jan,
       volume = {410},
       number = {2},
        pages = {1320-1348},
          doi = {10.1111/j.1365-2966.2010.17522.x},
archivePrefix = {arXiv},
       eprint = {1008.2736},
 primaryClass = {astro-ph.GA},
       adsurl = {https://ui.adsabs.harvard.edu/abs/2011MNRAS.410.1320R}
}

@ARTICLE{Boersma2012ApJ...753..168B,
       author = {{Boersma}, C. and {Rubin}, R.~H. and {Allamandola}, L.~J.},
        title = "{Spatial Analysis of the Polycyclic Aromatic Hydrocarbon Features Southeast of the Orion Bar}",
      journal = {\apj},
         year = 2012,
        month = jul,
       volume = {753},
       number = {2},
          eid = {168},
        pages = {168},
          doi = {10.1088/0004-637X/753/2/168},
       adsurl = {https://ui.adsabs.harvard.edu/abs/2012ApJ...753..168B}
}

@article{Wells2015PASP..127..646W,
	title        = {{The Mid-Infrared Instrument for the James Webb Space Telescope, VI: The Medium Resolution Spectrometer}},
	author       = {{Wells}, Martyn and {Pel}, J. -W. and {Glasse}, Alistair and {Wright}, G.~S. and {Aitink-Kroes}, Gabby and {Azzollini}, Ruym{\'a}n and {Beard}, Steven and {Brandl}, B.~R. and {Gallie}, Angus and {Geers}, V.~C. and {Glauser}, A.~M. and {Hastings}, Peter and {Henning}, Th. and {Jager}, Rieks and {Justtanont}, K. and {Kruizinga}, Bob and {Lahuis}, Fred and {Lee}, David and {Martinez-Delgado}, I. and {Mart{\'\i}nez-Galarza}, J.~R. and {Meijers}, M. and {Morrison}, Jane E. and {M{\"u}ller}, Friedrich and {Nakos}, Thodori and {O'Sullivan}, Brian and {Oudenhuysen}, Ad and {Parr-Burman}, P. and {Pauwels}, Evert and {Rohloff}, R. -R. and {Schmalzl}, Eva and {Sykes}, Jon and {Thelen}, M.~P. and {van Dishoeck}, E.~F. and {Vandenbussche}, Bart and {Venema}, Lars B. and {Visser}, Huib and {Waters}, L.~B.~F.~M. and {Wright}, David},
	year         = 2015,
	month        = jul,
	journal      = {\pasp},
	volume       = 127,
	number       = 953,
	pages        = 646,
	doi          = {10.1086/682281},
	archiveprefix = {arXiv},
	eprint       = {1508.03070},
	primaryclass = {astro-ph.IM},
	adsurl       = {https://ui.adsabs.harvard.edu/abs/2015PASP..127..646W}
}

@article{Wright2015PASP..127..595W,
	title        = {{The Mid-Infrared Instrument for the James Webb Space Telescope, II: Design and Build}},
	author       = {{Wright}, G.~S. and {Wright}, David and {Goodson}, G.~B. and {Rieke}, G.~H. and {Aitink-Kroes}, Gabby and {Amiaux}, J. and {Aricha-Yanguas}, Ana and {Azzollini}, Ruym{\'a}n and {Banks}, Kimberly and {Barrado-Navascues}, D. and {Belenguer-Davila}, T. and {Blommaert}, J.~A.~D.~L. and {Bouchet}, Patrice and {Brandl}, B.~R. and {Colina}, L. and {Detre}, {\"O}rs and {Diaz-Catala}, Eva and {Eccleston}, Paul and {Friedman}, Scott D. and {Garc{\'\i}a-Mar{\'\i}n}, Macarena and {G{\"u}del}, Manuel and {Glasse}, Alistair and {Glauser}, Adrian M. and {Greene}, T.~P. and {Groezinger}, Uli and {Grundy}, Tim and {Hastings}, Peter and {Henning}, Th. and {Hofferbert}, Ralph and {Hunter}, Faye and {Jessen}, N.~C. and {Justtanont}, K. and {Karnik}, Avinash R. and {Khorrami}, Mori A. and {Krause}, Oliver and {Labiano}, Alvaro and {Lagage}, P. -O. and {Langer}, Ulrich and {Lemke}, Dietrich and {Lim}, Tanya and {Lorenzo-Alvarez}, Jose and {Mazy}, Emmanuel and {McGowan}, Norman and {Meixner}, M.~E. and {Morris}, Nigel and {Morrison}, Jane E. and {M{\"u}ller}, Friedrich and {rgaard-Nielson}, H. -U. N{\o} and {Olofsson}, G{\"o}ran and {O'Sullivan}, Brian and {Pel}, J. -W. and {Penanen}, Konstantin and {Petach}, M.~B. and {Pye}, J.~P. and {Ray}, T.~P. and {Renotte}, Etienne and {Renouf}, Ian and {Ressler}, M.~E. and {Samara-Ratna}, Piyal and {Scheithauer}, Silvia and {Schneider}, Analyn and {Shaughnessy}, Bryan and {Stevenson}, Tim and {Sukhatme}, Kalyani and {Swinyard}, Bruce and {Sykes}, Jon and {Thatcher}, John and {Tikkanen}, Tuomo and {van Dishoeck}, E.~F. and {Waelkens}, C. and {Walker}, Helen and {Wells}, Martyn and {Zhender}, Alex},
	year         = 2015,
	month        = jul,
	journal      = {\pasp},
	volume       = 127,
	number       = 953,
	pages        = 595,
	doi          = {10.1086/682253},
	archiveprefix = {arXiv},
	eprint       = {1508.02333},
	primaryclass = {astro-ph.IM},
	adsurl       = {https://ui.adsabs.harvard.edu/abs/2015PASP..127..595W}
}

@ARTICLE{Wright2023PASP..135d8003W,
       author = {{Wright}, Gillian S. and {Rieke}, George H. and {Glasse}, Alistair and {Ressler}, Michael and {Garc{\'\i}a Mar{\'\i}n}, Macarena and {Aguilar}, Jonathan and {Alberts}, Stacey and {{\'A}lvarez-M{\'a}rquez}, Javier and {Argyriou}, Ioannis and {Banks}, Kimberly and {Baudoz}, Pierre and {Boccaletti}, Anthony and {Bouchet}, Patrice and {Bouwman}, Jeroen and {Brandl}, Bernard R. and {Breda}, David and {Bright}, Stacey and {Cale}, Steven and {Colina}, Luis and {Cossou}, Christophe and {Coulais}, Alain and {Cracraft}, Misty and {De Meester}, Wim and {Dicken}, Daniel and {Engesser}, Michael and {Etxaluze}, Mireya and {Fox}, Ori D. and {Friedman}, Scott and {Fu}, Henry and {Gasman}, Danny and {G{\'a}sp{\'a}r}, Andr{\'a}s and {Gastaud}, Ren{\'e} and {Geers}, Vincent and {Glauser}, Adrian Michael and {Gordon}, Karl D. and {Greene}, Thomas and {Greve}, Thomas R. and {Grundy}, Timothy and {G{\"u}del}, Manuel and {Guillard}, Pierre and {Haderlein}, Peter and {Hashimoto}, Ryan and {Henning}, Thomas and {Hines}, Dean and {Holler}, Bryan and {Detre}, {\"O}rs Hunor and {Jahromi}, Amir and {James}, Bryan and {Jones}, Olivia C. and {Justtanont}, Kay and {Kavanagh}, Patrick and {Kendrew}, Sarah and {Klaassen}, Pamela and {Krause}, Oliver and {Labiano}, Alvaro and {Lagage}, Pierre-Olivier and {Lambros}, Scott and {Larson}, Kirsten and {Law}, David and {Lee}, David and {Libralato}, Mattia and {Lorenzo Alverez}, Jose and {Meixner}, Margaret and {Morrison}, Jane and {Mueller}, Migo and {Murray}, Katherine and {Mycroft}, Matthew and {Myers}, Richard and {Nayak}, Omnarayani and {Naylor}, Bret and {Nickson}, Bryony and {Noriega-Crespo}, Alberto and {{\"O}stlin}, G{\"o}ran and {O'Sullivan}, Brian and {Ottens}, Richard and {Patapis}, Polychronis and {Penanen}, Konstantin and {Pietraszkiewicz}, Martin and {Ray}, Tom and {Regan}, Michael and {Roteliuk}, Anthony and {Royer}, Pierre and {Samara-Ratna}, Piyal and {Samuelson}, Bridget and {Sargent}, Beth A. and {Scheithauer}, Silvia and {Schneider}, Analyn and {Schreiber}, J{\"u}rgen and {Shaughnessy}, Bryan and {Sheehan}, Evan and {Shivaei}, Irene and {Sloan}, G.~C. and {Tamas}, Laszlo and {Teague}, Kelly and {Temim}, Tea and {Tikkanen}, Tuomo and {Tustain}, Samuel and {van Dishoeck}, Ewine F. and {Vandenbussche}, Bart and {Weilert}, Mark and {Whitehouse}, Paul and {Wolff}, Schuyler},
        title = "{The Mid-infrared Instrument for JWST and Its In-flight Performance}",
      journal = {\pasp},
         year = 2023,
        month = apr,
       volume = {135},
       number = {1046},
          eid = {048003},
        pages = {048003},
          doi = {10.1088/1538-3873/acbe66},
       adsurl = {https://ui.adsabs.harvard.edu/abs/2023PASP..135d8003W}
}

@ARTICLE{Argyriou2023A&A...675A.111A,
       author = {{Argyriou}, Ioannis and {Glasse}, Alistair and {Law}, David R. and {Labiano}, Alvaro and {{\'A}lvarez-M{\'a}rquez}, Javier and {Patapis}, Polychronis and {Kavanagh}, Patrick J. and {Gasman}, Danny and {Mueller}, Michael and {Larson}, Kirsten and {Vandenbussche}, Bart and {Glauser}, Adrian M. and {Royer}, Pierre and {Dicken}, Daniel and {Harkett}, Jake and {Sargent}, Beth A. and {Engesser}, Michael and {Jones}, Olivia C. and {Kendrew}, Sarah and {Noriega-Crespo}, Alberto and {Brandl}, Bernhard and {Rieke}, George H. and {Wright}, Gillian S. and {Lee}, David and {Wells}, Martyn},
        title = "{JWST MIRI flight performance: The Medium-Resolution Spectrometer}",
      journal = {\aap},
         year = 2023,
        month = jul,
       volume = {675},
          eid = {A111},
        pages = {A111},
          doi = {10.1051/0004-6361/202346489},
archivePrefix = {arXiv},
       eprint = {2303.13469},
 primaryClass = {astro-ph.IM},
       adsurl = {https://ui.adsabs.harvard.edu/abs/2023A&A...675A.111A}
}

@ARTICLE{Jakobsen2022A&A...661A..80J,
       author = {{Jakobsen}, P. and {Ferruit}, P. and {Alves de Oliveira}, C. and {Arribas}, S. and {Bagnasco}, G. and {Barho}, R. and {Beck}, T.~L. and {Birkmann}, S. and {B{\"o}ker}, T. and {Bunker}, A.~J. and et al.},
        title = "{The Near-Infrared Spectrograph (NIRSpec) on the James Webb Space Telescope. I. Overview of the instrument and its capabilities}",
      journal = {\aap},
         year = 2022,
        month = may,
       volume = {661},
          eid = {A80},
        pages = {A80},
          doi = {10.1051/0004-6361/202142663},
archivePrefix = {arXiv},
       eprint = {2202.03305},
 primaryClass = {astro-ph.IM},
       adsurl = {https://ui.adsabs.harvard.edu/abs/2022A&A...661A..80J}
}

@ARTICLE{Boker2023PASP..135c8001B,
       author = {{B{\"o}ker}, T. and {Beck}, T.~L. and {Birkmann}, S.~M. and {Giardino}, G. and {Keyes}, C. and {Kumari}, N. and {Muzerolle}, J. and {Rawle}, T. and {Zeidler}, P. and {Abul-Huda}, Y. and et al.},
        title = "{In-orbit Performance of the Near-infrared Spectrograph NIRSpec on the James Webb Space Telescope}",
      journal = {\pasp},
         year = 2023,
        month = mar,
       volume = {135},
       number = {1045},
          eid = {038001},
        pages = {038001},
          doi = {10.1088/1538-3873/acb846},
archivePrefix = {arXiv},
       eprint = {2301.13766},
 primaryClass = {astro-ph.IM},
       adsurl = {https://ui.adsabs.harvard.edu/abs/2023PASP..135c8001B}
}

@ARTICLE{Rigby2023PASP..135d8001R,
       author = {{Rigby}, Jane and {Perrin}, Marshall and {McElwain}, Michael and {Kimble}, Randy and {Friedman}, Scott and {Lallo}, Matt and {Doyon}, Ren{\'e} and {Feinberg}, Lee and {Ferruit}, Pierre and {Glasse}, Alistair and et al.},
        title = "{The Science Performance of JWST as Characterized in Commissioning}",
      journal = {\pasp},
         year = 2023,
        month = apr,
       volume = {135},
       number = {1046},
          eid = {048001},
        pages = {048001},
          doi = {10.1088/1538-3873/acb293},
archivePrefix = {arXiv},
       eprint = {2207.05632},
 primaryClass = {astro-ph.IM},
       adsurl = {https://ui.adsabs.harvard.edu/abs/2023PASP..135d8001R}
}

@ARTICLE{Rieke2023PASP..135b8001R,
       author = {{Rieke}, Marcia J. and {Kelly}, Douglas M. and {Misselt}, Karl and {Stansberry}, John and {Boyer}, Martha and {Beatty}, Thomas and {Egami}, Eiichi and {Florian}, Michael and {Greene}, Thomas P. and {Hainline}, Kevin and {Leisenring}, Jarron and {Roellig}, Thomas and {Schlawin}, Everett and {Sun}, Fengwu and {Tinnin}, Lee and {Williams}, Christina C. and {Willmer}, Christopher N.~A. and {Wilson}, Debra and {Clark}, Charles R. and {Rohrbach}, Scott and {Brooks}, Brian and {Canipe}, Alicia and {Correnti}, Matteo and {DiFelice}, Audrey and {Gennaro}, Mario and {Girard}, Julien H. and {Hartig}, George and {Hilbert}, Bryan and {Koekemoer}, Anton M. and {Nikolov}, Nikolay K. and {Pirzkal}, Norbert and {Rest}, Armin and {Robberto}, Massimo and {Sunnquist}, Ben and {Telfer}, Randal and {Wu}, Chi Rai and {Ferry}, Malcolm and {Lewis}, Dan and {Baum}, Stefi and {Beichman}, Charles and {Doyon}, Ren{\'e} and {Dressler}, Alan and {Eisenstein}, Daniel J. and {Ferrarese}, Laura and {Hodapp}, Klaus and {Horner}, Scott and {Jaffe}, Daniel T. and {Johnstone}, Doug and {Krist}, John and {Martin}, Peter and {McCarthy}, Donald W. and {Meyer}, Michael and {Rieke}, George H. and {Trauger}, John and {Young}, Erick T.},
        title = "{Performance of NIRCam on JWST in Flight}",
      journal = {\pasp},
         year = 2023,
        month = feb,
       volume = {135},
       number = {1044},
          eid = {028001},
        pages = {028001},
          doi = {10.1088/1538-3873/acac53},
archivePrefix = {arXiv},
       eprint = {2212.12069},
 primaryClass = {astro-ph.IM},
       adsurl = {https://ui.adsabs.harvard.edu/abs/2023PASP..135b8001R}
}

@MISC{Megeath2024jwst.prop.5804M,
       author = {{Megeath}, Tom and {Yang}, Yao-Lun and {Anglada}, Guillem and {Arce}, Hector G. and {Atnagulov}, Prabhani and {Beuther}, Henrik and {Bourke}, Tyler L. and {Caratti o Garatti}, Alessio and {Evans}, Neal J. and {Federman}, Sam and {Fiorellino}, Eleonora and {Fischer}, William J. and {Green}, Joel David and {Gutermuth}, Robert and {Hsieh}, Cheng-Han and {Karska}, Agata and {Klaassen}, Pamela and {Lee}, Jeong-Eun and {Looney}, Leslie and {Muzerolle Page}, James and {Narang}, Mayank and {Nazari}, Pooneh and {Neufeld}, David and {Offner}, Stella and {Osorio}, Mayra and {Manoj}, P. and {Rocha}, Will and {Rubinstein}, Adam E. and {Safron}, Emily and {Skretas}, Iason Michail and {Stanke}, Thomas and {Stutz}, Amelia Marie and {Tobin}, John and {Tyagi}, Himanshu and {Tychoniec}, Lukasz and {Van Dishoeck}, Ewine F. and {Watson}, Dan and {Zakri}, Wafa},
        title = "{HEFE: High Angular Resolution observations of Stellar Emergence in Filamentary Environments}",
 howpublished = {JWST Proposal. Cycle 3, ID. \#5804},
         year = 2024,
        month = feb,
        pages = {5804},
       adsurl = {https://ui.adsabs.harvard.edu/abs/2024jwst.prop.5804M}
}

@misc{Bushouse2024zndo..14153298B,
	title        = {{JWST Calibration Pipeline}},
	author       = {{Bushouse}, Howard and {Eisenhamer}, Jonathan and {Dencheva}, Nadia and {Davies}, James and {Greenfield}, Perry and {Morrison}, Jane and {Hodge}, Phil and {Simon}, Bernie and {Grumm}, David and {Droettboom}, Michael and {Slavich}, Edward and {Sosey}, Megan and {Pauly}, Tyler and {Miller}, Todd and {Jedrzejewski}, Robert and {Hack}, Warren and {Davis}, David and {Crawford}, Steven and {Law}, David and {Gordon}, Karl and {Regan}, Michael and {Cara}, Mihai and {MacDonald}, Ken and {Bradley}, Larry and {Shanahan}, Clare and {Jamieson}, William and {Teodoro}, Mairan and {Williams}, Thomas and {Pena-Guerrero}, Maria and {Graham}, Brett and {Molter}, Edward and {Brandt}, Timothy and {Hayes}, Christian and {Cooper}, Rachel and {Clarke}, Melanie},
	year         = 2024,
	month        = nov,
	publisher    = {Zenodo},
	doi          = {10.5281/zenodo.14153298},
	eid          = {10.5281/zenodo.14153298},
	version      = {1.16.1},
	adsurl       = {https://ui.adsabs.harvard.edu/abs/2024zndo..14153298B}
}

@ARTICLE{Wang2026PASP..138b4506W,
       author = {{Wang}, Kuo-Song and {Simmonds}, Robert and {Comrie}, Angus and {Hwang}, Yu-Hsuan and {Pi{\'n}ska}, Adrianna and {Harris}, Pamela and {Moraghan}, Anthony and {Pang}, Qi and {Raul-Omar}, Carli and {Hou}, Kuan-Chou and {Aikema}, David and {Chiang}, Cheng-Chin and {Chang}, Tien-Hao and {Hsu}, Shou-Chieh and {Lin}, Ming-Yi and {Gao}, Zhen-Kai and {Huang}, Po-Sheng and {Hibbard}, John and {Ott}, Juergen and {Collier}, Jordan and {Stoehr}, Felix and {Raba}, Ryan and {Kirkham}, Kechil and {Rosolowsky}, Erik and {Kern}, Jeff and {Lee}, Chin-Fei and {Taylor}, Russ and {CARTA Collaboration}},
        title = "{CARTA{\textemdash}Cube Analysis and Rendering Tool for Astronomy: A Tool for Big Imaging Data}",
      journal = {\pasp},
         year = 2026,
        month = feb,
       volume = {138},
       number = {2},
          eid = {024506},
        pages = {024506},
          doi = {10.1088/1538-3873/ae3eb4},
       adsurl = {https://ui.adsabs.harvard.edu/abs/2026PASP..138b4506W}
}

@ARTICLE{Arun2025AJ....170..196A,
       author = {{Arun}, R.},
        title = "{When the Wall Fell: Study of Polycyclic Aromatic Hydrocarbons in T Chamaeleontis Using JWST}",
      journal = {\aj},
         year = 2025,
        month = oct,
       volume = {170},
       number = {4},
          eid = {196},
        pages = {196},
          doi = {10.3847/1538-3881/adf637},
archivePrefix = {arXiv},
       eprint = {2507.21639},
 primaryClass = {astro-ph.SR},
       adsurl = {https://ui.adsabs.harvard.edu/abs/2025AJ....170..196A}
}

@ARTICLE{Shannon2015ApJ...811..153S,
       author = {{Shannon}, M.~J. and {Stock}, D.~J. and {Peeters}, E.},
        title = "{Probing the Ionization States of Polycyclic Aromatic Hydrocarbons via the 15-20 {\ensuremath{\mu}}m Emission Bands}",
      journal = {\apj},
         year = 2015,
        month = oct,
       volume = {811},
       number = {2},
          eid = {153},
        pages = {153},
          doi = {10.1088/0004-637X/811/2/153},
archivePrefix = {arXiv},
       eprint = {1508.04766},
 primaryClass = {astro-ph.GA},
       adsurl = {https://ui.adsabs.harvard.edu/abs/2015ApJ...811..153S}
}

@ARTICLE{Hudgins1999ApJ...516L..41H,
       author = {{Hudgins}, Douglas M. and {Allamandola}, L.~J.},
        title = "{Interstellar PAH Emission in the 11-14 Micron Region: New Insightsfrom Laboratory Data and a Tracer of Ionized PAHS}",
      journal = {\apjl},
         year = 1999,
        month = may,
       volume = {516},
       number = {1},
        pages = {L41-L44},
          doi = {10.1086/311989},
       adsurl = {https://ui.adsabs.harvard.edu/abs/1999ApJ...516L..41H}
}

@INPROCEEDINGS{Tielens2011EAS....46....3T,
       author = {{Tielens}, A.~G.~G.~M.},
        title = "{25 years of PAH hypothesis}",
    booktitle = {EAS Publications Series},
         year = 2011,
       editor = {{Joblin}, C. and {Tielens}, A.~G.~G.~M.},
       series = {EAS Publications Series},
       volume = {46},
        month = mar,
    publisher = {EDP},
        pages = {3-10},
          doi = {10.1051/eas/1146001},
       adsurl = {https://ui.adsabs.harvard.edu/abs/2011EAS....46....3T}
}

@ARTICLE{Bauschlicher2008ApJ...678..316B,
       author = {{Bauschlicher}, Jr., Charles W. and {Peeters}, Els and {Allamandola}, Louis J.},
        title = "{The Infrared Spectra of Very Large, Compact, Highly Symmetric, Polycyclic Aromatic Hydrocarbons (PAHs)}",
      journal = {\apj},
         year = 2008,
        month = may,
       volume = {678},
       number = {1},
        pages = {316-327},
          doi = {10.1086/533424},
archivePrefix = {arXiv},
       eprint = {0802.1071},
 primaryClass = {astro-ph},
       adsurl = {https://ui.adsabs.harvard.edu/abs/2008ApJ...678..316B}
}

@ARTICLE{Khan2026A&A...709A..39K,
       author = {{Khan}, Baria and {Daza Rodriguez}, Samuel A. and {Peeters}, Els and {Tielens}, Alexander G.~G.~M. and {Onaka}, Takashi and {Cami}, Jan and {Schefter}, Bethany and {Boersma}, Christiaan and {Alarc{\'o}n}, Felipe and {Bern{\'e}}, Olivier and {Canin}, Am{\'e}lie and {Chown}, Ryan and {Dartois}, Emmanuel and {Goicoechea}, Javier R. and {Habart}, Emilie and {Kannavou}, Olga and {Maragkoudakis}, Alexandros and {Pathak}, Amit and {Ricca}, Alessandra and {Rouill{\'e}}, Ga{\"e}l and {Sales}, Dinalva A. and {Schroetter}, Ilane and {Sidhu}, Ameek and {Trahin}, Boris and {Van De Putte}, Dries and {Zhang}, Yong and {Zettergren}, Henning},
        title = "{PDRs4All: XX. The 6─9 {\ensuremath{\mu}}m region as a probe of PAH charge and size in the Orion Bar}",
      journal = {\aap},
         year = 2026,
        month = may,
       volume = {709},
          eid = {A39},
        pages = {A39},
          doi = {10.1051/0004-6361/202557535},
archivePrefix = {arXiv},
       eprint = {2510.06167},
 primaryClass = {astro-ph.GA},
       adsurl = {https://ui.adsabs.harvard.edu/abs/2026A&A...709A..39K}
}

@ARTICLE{Ricca2012ApJ...754...75R,
       author = {{Ricca}, Alessandra and {Bauschlicher}, Jr., Charles W. and {Boersma}, Christiaan and {Tielens}, Alexander G.~G.~M. and {Allamandola}, Louis J.},
        title = "{The Infrared Spectroscopy of Compact Polycyclic Aromatic Hydrocarbons Containing up to 384 Carbons}",
      journal = {\apj},
         year = 2012,
        month = jul,
       volume = {754},
       number = {1},
          eid = {75},
        pages = {75},
          doi = {10.1088/0004-637X/754/1/75},
       adsurl = {https://ui.adsabs.harvard.edu/abs/2012ApJ...754...75R}
}

@ARTICLE{Maragkoudakis2020MNRAS.494..642M,
       author = {{Maragkoudakis}, A. and {Peeters}, E. and {Ricca}, A.},
        title = "{Probing the size and charge of polycyclic aromatic hydrocarbons}",
      journal = {\mnras},
         year = 2020,
        month = may,
       volume = {494},
       number = {1},
        pages = {642-664},
          doi = {10.1093/mnras/staa681},
archivePrefix = {arXiv},
       eprint = {2003.02823},
 primaryClass = {astro-ph.GA},
       adsurl = {https://ui.adsabs.harvard.edu/abs/2020MNRAS.494..642M}
}

@ARTICLE{Mattioda2020ApJS..251...22M,
       author = {{Mattioda}, A.~L. and {Hudgins}, D.~M. and {Boersma}, C. and {Bauschlicher}, Jr., C.~W. and {Ricca}, A. and {Cami}, J. and {Peeters}, E. and {S{\'a}nchez de Armas}, F. and {Puerta Saborido}, G. and {Allamandola}, L.~J.},
        title = "{The NASA Ames PAH IR Spectroscopic Database: The Laboratory Spectra}",
      journal = {\apjs},
         year = 2020,
        month = dec,
       volume = {251},
       number = {2},
          eid = {22},
        pages = {22},
          doi = {10.3847/1538-4365/abc2c8},
       adsurl = {https://ui.adsabs.harvard.edu/abs/2020ApJS..251...22M}
}

@ARTICLE{Maragkoudakis2026A&A...709A..38M,
       author = {{Maragkoudakis}, Alexandros and {Boersma}, Christiaan and {Peeters}, Els and {Allamandola}, Louis J. and {Temi}, Pasquale and {Esposito}, Vincent J. and {Bregman}, Jesse D. and {Ricca}, Alessandra and {Alarc{\'o}n}, Felipe and {Bern{\'e}}, Olivier and {Buragohain}, Mridusmita and {Cami}, Jan and {Canin}, Am{\'e}lie and {Chown}, Ryan and {Dartois}, Emmanuel and {Fuente}, Asunci{\'o}n and {Goicoechea}, Javier R. and {Habart}, Emilie and {Kannavou}, Olga and {Khan}, Baria and {Lai}, Thomas S.-Y. and {Onaka}, Takashi and {Van De Putte}, Dries and {Schroetter}, Ilane and {Sidhu}, Ameek and {Tielens}, Alexander G.~G.~M. and {Trahin}, Boris and {Zhang}, Yong},
        title = "{PDRs4All: XIX. The evolution of the PAH ionisation and PAH size distribution across the Orion Bar}",
      journal = {\aap},
         year = 2026,
        month = may,
       volume = {709},
          eid = {A38},
        pages = {A38},
          doi = {10.1051/0004-6361/202556975},
archivePrefix = {arXiv},
       eprint = {2601.23282},
 primaryClass = {astro-ph.GA},
       adsurl = {https://ui.adsabs.harvard.edu/abs/2026A&A...709A..38M}
}

@ARTICLE{Berne2013A&A...550L...4B,
       author = {{Bern{\'e}}, O. and {Mulas}, G. and {Joblin}, C.},
        title = "{Interstellar C$_{60}$$^{+}$}",
      journal = {\aap},
         year = 2013,
        month = feb,
       volume = {550},
          eid = {L4},
        pages = {L4},
          doi = {10.1051/0004-6361/201220730},
archivePrefix = {arXiv},
       eprint = {1211.7252},
 primaryClass = {astro-ph.GA},
       adsurl = {https://ui.adsabs.harvard.edu/abs/2013A&A...550L...4B}
}

@ARTICLE{Peeters2024A&A...685A..74P,
       author = {{Peeters}, Els and {Habart}, Emilie and {Bern{\'e}}, Olivier and {Sidhu}, Ameek and {Chown}, Ryan and {Van De Putte}, Dries and {Trahin}, Boris and {Schroetter}, Ilane and {Canin}, Am{\'e}lie and {Alarc{\'o}n}, Felipe and {Schefter}, Bethany and {Khan}, Baria and {Pasquini}, Sofia and {Tielens}, Alexander G.~G.~M. and {Wolfire}, Mark G. and {Dartois}, Emmanuel and {Goicoechea}, Javier R. and {Maragkoudakis}, Alexandros and {Onaka}, Takashi and {Pound}, Marc W. and {Vicente}, S{\'\i}lvia and {Abergel}, Alain and {Bergin}, Edwin A. and {Bernard-Salas}, Jeronimo and {Boersma}, Christiaan and {Bron}, Emeric and {Cami}, Jan and {Cuadrado}, Sara and {Dicken}, Daniel and {Elyajouri}, Meriem and {Fuente}, Asunci{\'o}n and {Gordon}, Karl D. and {Issa}, Lina and {Joblin}, Christine and {Kannavou}, Olga and {Lacinbala}, Ozan and {Languignon}, David and {Le Gal}, Romane and {Meshaka}, Raphael and {Okada}, Yoko and {Robberto}, Massimo and {R{\"o}llig}, Markus and {Schirmer}, Thi{\'e}baut and {Tabone}, Benoit and {Zannese}, Marion and {Aleman}, Isabel and {Allamandola}, Louis and {Auchettl}, Rebecca and {Baratta}, Giuseppe Antonio and {Bejaoui}, Salma and {Bera}, Partha P. and {Black}, John H. and {Boulanger}, Francois and {Bouwman}, Jordy and {Brandl}, Bernhard and {Brechignac}, Philippe and {Br{\"u}nken}, Sandra and {Buragohain}, Mridusmita and {Burkhardt}, Andrew and {Candian}, Alessandra and {Cazaux}, St{\'e}phanie and {Cernicharo}, Jose and {Chabot}, Marin and {Chakraborty}, Shubhadip and {Champion}, Jason and {Colgan}, Sean W.~J. and {Cooke}, Ilsa R. and {Coutens}, Audrey and {Cox}, Nick L.~J. and {Demyk}, Karine and {Meyer}, Jennifer Donovan and {Foschino}, Sacha and {Garc{\'\i}a-Lario}, Pedro and {Gerin}, Maryvonne and {Gottlieb}, Carl A. and {Guillard}, Pierre and {Gusdorf}, Antoine and {Hartigan}, Patrick and {He}, Jinhua and {Herbst}, Eric and {Hornekaer}, Liv and {J{\"a}ger}, Cornelia and {Janot-Pacheco}, Eduardo and {Kaufman}, Michael and {Kendrew}, Sarah and {Kirsanova}, Maria S. and {Klaassen}, Pamela and {Kwok}, Sun and {Labiano}, {\'A}lvaro and {Lai}, Thomas S.-Y. and {Lee}, Timothy J. and {Lefloch}, Bertrand and {Le Petit}, Franck and {Li}, Aigen and {Linz}, Hendrik and {Mackie}, Cameron J. and {Madden}, Suzanne C. and {Mascetti}, Jo{\"e}lle and {McGuire}, Brett A. and {Merino}, Pablo and {Micelotta}, Elisabetta R. and {Misselt}, Karl and {Morse}, Jon A. and {Mulas}, Giacomo and {Neelamkodan}, Naslim and {Ohsawa}, Ryou and {Paladini}, Roberta and {Palumbo}, Maria Elisabetta and {Pathak}, Amit and {Pendleton}, Yvonne J. and {Petrignani}, Annemieke and {Pino}, Thomas and {Puga}, Elena and {Rangwala}, Naseem and {Rapacioli}, Mathias and {Ricca}, Alessandra and {Roman-Duval}, Julia and {Roser}, Joseph and {Roueff}, Evelyne and {Rouill{\'e}}, Ga{\"e}l and {Salama}, Farid and {Sales}, Dinalva A. and {Sandstrom}, Karin and {Sarre}, Peter and {Sciamma-O'Brien}, Ella and {Sellgren}, Kris and {Shenoy}, Sachindev S. and {Teyssier}, David and {Thomas}, Richard D. and {Togi}, Aditya and {Verstraete}, Laurent and {Witt}, Adolf N. and {Wootten}, Alwyn and {Ysard}, Nathalie and {Zettergren}, Henning and {Zhang}, Yong and {Zhang}, Ziwei E. and {Zhen}, Junfeng},
        title = "{PDRs4All: III. JWST's NIR spectroscopic view of the Orion Bar}",
      journal = {\aap},
         year = 2024,
        month = may,
       volume = {685},
          eid = {A74},
        pages = {A74},
          doi = {10.1051/0004-6361/202348244},
archivePrefix = {arXiv},
       eprint = {2310.08720},
 primaryClass = {astro-ph.GA},
       adsurl = {https://ui.adsabs.harvard.edu/abs/2024A&A...685A..74P}
}

@ARTICLE{Berne2015A&A...577A.133B,
       author = {{Bern{\'e}}, O. and {Montillaud}, J. and {Joblin}, C.},
        title = "{Top-down formation of fullerenes in the interstellar medium}",
      journal = {\aap},
         year = 2015,
        month = may,
       volume = {577},
          eid = {A133},
        pages = {A133},
          doi = {10.1051/0004-6361/201425338},
       adsurl = {https://ui.adsabs.harvard.edu/abs/2015A&A...577A.133B}
}

@ARTICLE{Astropy2022ApJ...935..167A,
       author = {{Astropy Collaboration} and {Price-Whelan}, Adrian M. and {Lim}, Pey Lian and {Earl}, Nicholas and {Starkman}, Nathaniel and {Bradley}, Larry and {Shupe}, David L. and {Patil}, Aarya A. and {Corrales}, Lia and {Brasseur}, C.~E. and {N{\"o}the}, Maximilian and {Donath}, Axel and {Tollerud}, Erik and {Morris}, Brett M. and {Ginsburg}, Adam and {Vaher}, Eero and {Weaver}, Benjamin A. and {Tocknell}, James and {Jamieson}, William and {van Kerkwijk}, Marten H. and {Robitaille}, Thomas P. and {Merry}, Bruce and {Bachetti}, Matteo and {G{\"u}nther}, H. Moritz and {Aldcroft}, Thomas L. and {Alvarado-Montes}, Jaime A. and {Archibald}, Anne M. and {B{\'o}di}, Attila and {Bapat}, Shreyas and {Barentsen}, Geert and {Baz{\'a}n}, Juanjo and {Biswas}, Manish and {Boquien}, M{\'e}d{\'e}ric and {Burke}, D.~J. and {Cara}, Daria and {Cara}, Mihai and {Conroy}, Kyle E. and {Conseil}, Simon and {Craig}, Matthew W. and {Cross}, Robert M. and {Cruz}, Kelle L. and {D'Eugenio}, Francesco and {Dencheva}, Nadia and {Devillepoix}, Hadrien A.~R. and {Dietrich}, J{\"o}rg P. and {Eigenbrot}, Arthur Davis and {Erben}, Thomas and {Ferreira}, Leonardo and {Foreman-Mackey}, Daniel and {Fox}, Ryan and {Freij}, Nabil and {Garg}, Suyog and {Geda}, Robel and {Glattly}, Lauren and {Gondhalekar}, Yash and {Gordon}, Karl D. and {Grant}, David and {Greenfield}, Perry and {Groener}, Austen M. and {Guest}, Steve and {Gurovich}, Sebastian and {Handberg}, Rasmus and {Hart}, Akeem and {Hatfield-Dodds}, Zac and {Homeier}, Derek and {Hosseinzadeh}, Griffin and {Jenness}, Tim and {Jones}, Craig K. and {Joseph}, Prajwel and {Kalmbach}, J. Bryce and {Karamehmetoglu}, Emir and {Ka{\l}uszy{\'n}ski}, Miko{\l}aj and {Kelley}, Michael S.~P. and {Kern}, Nicholas and {Kerzendorf}, Wolfgang E. and {Koch}, Eric W. and {Kulumani}, Shankar and {Lee}, Antony and {Ly}, Chun and {Ma}, Zhiyuan and {MacBride}, Conor and {Maljaars}, Jakob M. and {Muna}, Demitri and {Murphy}, N.~A. and {Norman}, Henrik and {O'Steen}, Richard and {Oman}, Kyle A. and {Pacifici}, Camilla and {Pascual}, Sergio and {Pascual-Granado}, J. and {Patil}, Rohit R. and {Perren}, Gabriel I. and {Pickering}, Timothy E. and {Rastogi}, Tanuj and {Roulston}, Benjamin R. and {Ryan}, Daniel F. and {Rykoff}, Eli S. and {Sabater}, Jose and {Sakurikar}, Parikshit and {Salgado}, Jes{\'u}s and {Sanghi}, Aniket and {Saunders}, Nicholas and {Savchenko}, Volodymyr and {Schwardt}, Ludwig and {Seifert-Eckert}, Michael and {Shih}, Albert Y. and {Jain}, Anany Shrey and {Shukla}, Gyanendra and {Sick}, Jonathan and {Simpson}, Chris and {Singanamalla}, Sudheesh and {Singer}, Leo P. and {Singhal}, Jaladh and {Sinha}, Manodeep and {Sip{\H{o}}cz}, Brigitta M. and {Spitler}, Lee R. and {Stansby}, David and {Streicher}, Ole and {{\v{S}}umak}, Jani and {Swinbank}, John D. and {Taranu}, Dan S. and {Tewary}, Nikita and {Tremblay}, Grant R. and {de Val-Borro}, Miguel and {Van Kooten}, Samuel J. and {Vasovi{\'c}}, Zlatan and {Verma}, Shresth and {de Miranda Cardoso}, Jos{\'e} Vin{\'\i}cius and {Williams}, Peter K.~G. and {Wilson}, Tom J. and {Winkel}, Benjamin and {Wood-Vasey}, W.~M. and {Xue}, Rui and {Yoachim}, Peter and {Zhang}, Chen and {Zonca}, Andrea and {Astropy Project Contributors}},
        title = "{The Astropy Project: Sustaining and Growing a Community-oriented Open-source Project and the Latest Major Release (v5.0) of the Core Package}",
      journal = {\apj},
         year = 2022,
        month = aug,
       volume = {935},
       number = {2},
          eid = {167},
        pages = {167},
          doi = {10.3847/1538-4357/ac7c74},
archivePrefix = {arXiv},
       eprint = {2206.14220},
 primaryClass = {astro-ph.IM},
       adsurl = {https://ui.adsabs.harvard.edu/abs/2022ApJ...935..167A}
}

@ARTICLE{Zhen2014ApJ...797L..30Z,
       author = {{Zhen}, Junfeng and {Castellanos}, Pablo and {Paardekooper}, Daniel M. and {Linnartz}, Harold and {Tielens}, Alexander G.~G.~M.},
        title = "{Laboratory Formation of Fullerenes from PAHs: Top-down Interstellar Chemistry}",
      journal = {\apjl},
         year = 2014,
        month = dec,
       volume = {797},
       number = {2},
          eid = {L30},
        pages = {L30},
          doi = {10.1088/2041-8205/797/2/L30},
archivePrefix = {arXiv},
       eprint = {1411.7230},
 primaryClass = {astro-ph.IM},
       adsurl = {https://ui.adsabs.harvard.edu/abs/2014ApJ...797L..30Z}
}

@ARTICLE{Marconi1998A&A...330..696M,
       author = {{Marconi}, A. and {Testi}, L. and {Natta}, A. and {Walmsley}, C.~M.},
        title = "{Near infrared spectra of the Orion bar}",
      journal = {\aap},
         year = 1998,
        month = feb,
       volume = {330},
        pages = {696-710},
          doi = {10.48550/arXiv.astro-ph/9710051},
archivePrefix = {arXiv},
       eprint = {astro-ph/9710051},
 primaryClass = {astro-ph},
       adsurl = {https://ui.adsabs.harvard.edu/abs/1998A&A...330..696M}
}

@ARTICLE{Kroto1985Natur.318..162K,
       author = {{Kroto}, H.~W. and {Heath}, J.~R. and {Obrien}, S.~C. and {Curl}, R.~F. and {Smalley}, R.~E.},
        title = "{C$_{60}$: Buckminsterfullerene}",
      journal = {\nat},
         year = 1985,
        month = nov,
       volume = {318},
       number = {6042},
        pages = {162-163},
          doi = {10.1038/318162a0},
       adsurl = {https://ui.adsabs.harvard.edu/abs/1985Natur.318..162K}
}

@ARTICLE{Zhang2025ApJS..280....4Z,
       author = {{Zhang}, Congcong and {Hales}, Joelene and {Peeters}, Els and {Cami}, Jan and {Sidhu}, Ameek and {Zhen}, Junfeng},
        title = "{A JWST Study of Polycyclic Aromatic Hydrocarbon Emission in a Region of 30 Doradus}",
      journal = {\apjs},
         year = 2025,
        month = sep,
       volume = {280},
       number = {1},
          eid = {4},
        pages = {4},
          doi = {10.3847/1538-4365/adea6b},
archivePrefix = {arXiv},
       eprint = {2410.18909},
 primaryClass = {astro-ph.GA},
       adsurl = {https://ui.adsabs.harvard.edu/abs/2025ApJS..280....4Z}
}

@ARTICLE{Potapov2026A&A...711A.135P,
       author = {{Potapov}, Alexey and {Kalambkar}, Piyush and {Bouwman}, Jeroen and {Boersma}, Christiaan and {Terada}, Hiroshi and {Rocha}, Will R. and {Linz}, Hendrik},
        title = "{First detection of HDO ice in a protoplanetary disk}",
      journal = {\aap},
         year = 2026,
        month = jul,
       volume = {711},
          eid = {A135},
        pages = {A135},
          doi = {10.1051/0004-6361/202659525},
archivePrefix = {arXiv},
       eprint = {2606.10888},
 primaryClass = {astro-ph.EP},
       adsurl = {https://ui.adsabs.harvard.edu/abs/2026A&A...711A.135P}
}

@ARTICLE{Sellgren2007ApJ...659.1338S,
       author = {{Sellgren}, K. and {Uchida}, K.~I. and {Werner}, M.~W.},
        title = "{The 15-20 {\ensuremath{\mu}}m Spitzer Spectra of Interstellar Emission Features in NGC 7023}",
      journal = {\apj},
         year = 2007,
        month = apr,
       volume = {659},
       number = {2},
        pages = {1338-1351},
          doi = {10.1086/511805},
archivePrefix = {arXiv},
       eprint = {astro-ph/0612544},
 primaryClass = {astro-ph},
       adsurl = {https://ui.adsabs.harvard.edu/abs/2007ApJ...659.1338S}
}

@ARTICLE{Castellanos2014ApJ...794...83C,
       author = {{Castellanos}, Pablo and {Bern{\'e}}, Olivier and {Sheffer}, Yaron and {Wolfire}, Mark G. and {Tielens}, Alexander G.~G.~M.},
        title = "{C$_{60}$ in Photodissociation Regions}",
      journal = {\apj},
         year = 2014,
        month = oct,
       volume = {794},
       number = {1},
          eid = {83},
        pages = {83},
          doi = {10.1088/0004-637X/794/1/83},
archivePrefix = {arXiv},
       eprint = {1410.2106},
 primaryClass = {astro-ph.GA},
       adsurl = {https://ui.adsabs.harvard.edu/abs/2014ApJ...794...83C}
}

@ARTICLE{Micelotta2012ApJ...761...35M,
       author = {{Micelotta}, Elisabetta R. and {Jones}, Anthony P. and {Cami}, Jan and {Peeters}, Els and {Bernard-Salas}, Jeronimo and {Fanchini}, Giovanni},
        title = "{The Formation of Cosmic Fullerenes from Arophatic Clusters}",
      journal = {\apj},
         year = 2012,
        month = dec,
       volume = {761},
       number = {1},
          eid = {35},
        pages = {35},
          doi = {10.1088/0004-637X/761/1/35},
archivePrefix = {arXiv},
       eprint = {1207.5817},
 primaryClass = {astro-ph.GA},
       adsurl = {https://ui.adsabs.harvard.edu/abs/2012ApJ...761...35M}
}

@article{Labiano2021AA...656A..57L,
	title        = {{Wavelength calibration and resolving power of the JWST MIRI Medium Resolution Spectrometer}},
	author       = {{Labiano}, A. and {Argyriou}, I. and {{\'A}lvarez-M{\'a}rquez}, J. and {Glasse}, A. and {Glauser}, A. and {Patapis}, P. and {Law}, D. and {Brandl}, B.~R. and {Justtanont}, K. and {Lahuis}, F. and {Mart{\'\i}nez-Galarza}, J.~R. and {Mueller}, M. and {Noriega-Crespo}, A. and {Royer}, P. and {Shaughnessy}, B. and {Vandenbussche}, B.},
	year         = 2021,
	month        = dec,
	journal      = {\aap},
	volume       = 656,
	pages        = {A57},
	doi          = {10.1051/0004-6361/202140614},
	eid          = {A57},
	archiveprefix = {arXiv},
	eprint       = {2109.04254},
	primaryclass = {astro-ph.IM},
	adsurl       = {https://ui.adsabs.harvard.edu/abs/2021A\&A...656A..57L}
}

@ARTICLE{Croiset2016A&A...590A..26C,
       author = {{Croiset}, B.~A. and {Candian}, A. and {Bern{\'e}}, O. and {Tielens}, A.~G.~G.~M.},
        title = "{Mapping PAH sizes in NGC 7023 with SOFIA}",
      journal = {\aap},
         year = 2016,
        month = may,
       volume = {590},
          eid = {A26},
        pages = {A26},
          doi = {10.1051/0004-6361/201527714},
archivePrefix = {arXiv},
       eprint = {1603.02577},
 primaryClass = {astro-ph.GA},
       adsurl = {https://ui.adsabs.harvard.edu/abs/2016A&A...590A..26C}
}

@ARTICLE{Pabst2022A&A...658A..98P,
       author = {{Pabst}, C.~H.~M. and {Goicoechea}, J.~R. and {Hacar}, A. and {Teyssier}, D. and {Bern{\'e}}, O. and {Wolfire}, M.~G. and {Higgins}, R.~D. and {Chambers}, E.~T. and {Kabanovic}, S. and {G{\"u}sten}, R. and others},
        title = "{[C II] 158 {\ensuremath{\mu}}m line emission from Orion A. II. Photodissociation region physics}",
      journal = {\aap},
         year = 2022,
        month = feb,
       volume = {658},
          eid = {A98},
        pages = {A98},
          doi = {10.1051/0004-6361/202140805},
archivePrefix = {arXiv},
       eprint = {2111.12363},
 primaryClass = {astro-ph.GA},
       adsurl = {https://ui.adsabs.harvard.edu/abs/2022A&A...658A..98P}
}

@ARTICLE{Maragkoudakis2023MNRAS.524.3429M,
       author = {{Maragkoudakis}, A. and {Peeters}, E. and {Ricca}, A. and {Boersma}, C.},
        title = "{Polycyclic aromatic hydrocarbon size tracers}",
      journal = {\mnras},
         year = 2023,
        month = sep,
       volume = {524},
       number = {3},
        pages = {3429-3436},
          doi = {10.1093/mnras/stad2062},
archivePrefix = {arXiv},
       eprint = {2307.03743},
 primaryClass = {astro-ph.GA},
       adsurl = {https://ui.adsabs.harvard.edu/abs/2023MNRAS.524.3429M}
}

@ARTICLE{Law2025AJ....169...67L,
       author = {{Law}, David R. and {Argyriou}, Ioannis and {Gordon}, Karl D. and {Sloan}, G.~C. and {Gasman}, Danny and {Glasse}, Alistair and {Larson}, Kirsten and {Fletcher}, Leigh N. and {Labiano}, Alvaro and {Noriega-Crespo}, Alberto},
        title = "{The James Webb Space Telescope Absolute Flux Calibration. III. Mid-infrared Instrument Medium Resolution Integral Field Unit Spectrometer}",
      journal = {\aj},
         year = 2025,
        month = feb,
       volume = {169},
       number = {2},
          eid = {67},
        pages = {67},
          doi = {10.3847/1538-3881/ad9685},
archivePrefix = {arXiv},
       eprint = {2409.15435},
 primaryClass = {astro-ph.IM},
       adsurl = {https://ui.adsabs.harvard.edu/abs/2025AJ....169...67L}
}

@INPROCEEDINGS{Cami2011IAUS..280..216C,
       author = {{Cami}, Jan and {Bernard-Salas}, Jeronimo and {Peeters}, Els and {Malek}, Sarah E.},
        title = "{Fullerenes in Circumstellar and Interstellar Environments}",
    booktitle = {The Molecular Universe},
         year = 2011,
       editor = {{Cernicharo}, Jos{\'e} and {Bachiller}, Rafael},
       series = {IAU Symposium},
       volume = {280},
        month = dec,
        pages = {216-227},
          doi = {10.1017/S1743921311024999},
archivePrefix = {arXiv},
       eprint = {1111.2254},
 primaryClass = {astro-ph.GA},
       adsurl = {https://ui.adsabs.harvard.edu/abs/2011IAUS..280..216C}
}
\bibliographystyle{aasjournalv7}



\end{document}